\documentclass[11pt,twoside,a4paper,cmspaper,final,collab]{cms-tdr}
\def\svnVersion{cbf59a6-D}\def\svnDate{2026/11/24}\def\cmsCernNoTag{CERN-EP-2026-304}\def\cmsCernDate{\today}\def\cmsMessage{Submitted to the Journal of High Energy Physics}
\begin{document}\cmsNoteHeader{SMP-24-011}

\newcommand{\WW}{\ensuremath{\PW\PW}\xspace}
\newcommand{\pttauh}{\ensuremath{\pt^{\tauh}}\xspace}
\newcommand{\ptell}{\ensuremath{\pt^{\Pell}}\xspace}
\newcommand{\mvis}{\ensuremath{m_{\mathrm{vis}}\xspace}}
\newcommand{\ptltauh}{\ensuremath{\vec{\pt}_{\Pell\tauh}\xspace}}
\newcommand{\moneT}{\ensuremath{m_{1\mathrm{T}}\xspace}}
\newcommand{\mcircone}{\ensuremath{m_{\circ1}\xspace}}

\providecommand{\cmsTable}[1]{\resizebox{\textwidth}{!}{#1}}

\newlength\cmsTabSkip\setlength{\cmsTabSkip}{1ex}

\cmsNoteHeader{SMP-24-011}
\title{Measurement of inclusive \texorpdfstring{$\PWp\PWm$}{W+W-} and \texorpdfstring{\ttbar}{ttbar} cross sections with one \texorpdfstring{\PGt}{tau} lepton in the final state in proton-proton collisions at \texorpdfstring{$\sqrt{s}=13.6\TeV$}{sqrt(s) = 13 TeV}}

\date{\today}

\abstract{
A measurement of the opposite-sign \PW boson pair production (\WW) and top quark pair production (\ttbar) cross sections is presented. The data used in this study correspond to an integrated luminosity of 62\fbinv, recorded with the CMS detector in 2022--2023 in proton-proton collisions at $\sqrt{s}=13.6\TeV$. Events are selected by requiring one light lepton \Pell (electron or muon) and a hadronically decaying \PGt lepton (\tauh), to target the process $\WW\to \Pell(\Pe,\PGm)\tauh\PGn\PAGn$. This is the first \WW measurement at the LHC that includes hadronic $\PGt$ lepton decays. The \ttbar cross section is measured simultaneously in the final state that includes a \tauh candidate, $\ttbar\to \Pell (\Pe,\PGm)\tauh\PGn\PAGn\PQb\PAQb$. The cross sections are extracted from the joint fit of several orthogonal signal- and background-enriched event samples, separated based on the relative charge sign of the leptons and the number of \PQb quark jets. The measured inclusive \WW and \ttbar production cross sections are $\sigma_{\WW}=144\pm12\unit{pb}$ and $\sigma_{\ttbar}=908\pm33\unit{pb}$, in agreement with the standard model predictions.
}
\hypersetup{
pdfauthor={CMS Collaboration},
pdftitle={Measurement of inclusive W+W- and ttbar cross sections with one tau lepton in the final state in proton-proton collisions at sqrt(s)= 13.6 TeV},
pdfsubject={CMS},
pdfkeywords={CMS, SMP, hadronic tau, Run 3}}

\maketitle 

\section{Introduction}
\label{sec:introduction}

\begin{figure}[htp]
\centering
\includegraphics[width=0.23\textwidth]{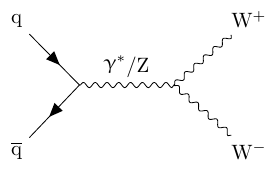}
\raisebox{0.1\height}{\includegraphics[width=0.23\textwidth]{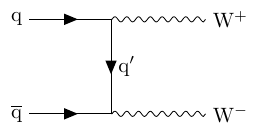}}
\raisebox{0.2\height}{\includegraphics[width=0.27\textwidth]{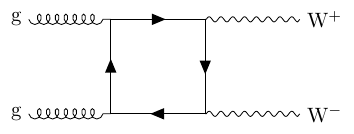}}
\includegraphics[width=0.23\textwidth]{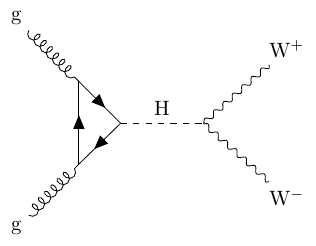}
\caption{Feynman diagrams for SM $\WW$ production at leading order. From left to right: $\qqbar$ initiated $s$-channel production, $\qqbar$ initiated $t$-channel production, $\Pg\Pg$ initiated non-resonant production and $\Pg\Pg\to\PH\to\WW$ resonant production.}
\label{Fig:FeynmanDiagrams}
\end{figure}

The measurement of opposite-sign $\PW$ boson pair production ($\PW\PW$ in what follows) is an important probe of the standard model (SM), as it is sensitive to both the properties of the electroweak (EW) theory (including boson self-interactions) and quantum chromodynamics (QCD). Furthermore, this process can be a significant background for rarer processes, such as Higgs boson production, or searches for beyond-the-SM (BSM) physics. Therefore, thoroughly studying this process helps us to improve our understanding of the SM and our sensitivity to BSM physics. The $\PW\PW$ cross section at the CERN LHC has been measured at 7\TeV~\cite{ATLAS:2012mec,CMS:2013yaa}, 8\TeV~\cite{CMS:2015sga, ATLAS:2016wpd}, 13\TeV~\cite{ATLAS:2019nkz,CMS:2020mxy,ATLAS:2021jgw}, and 13.6\TeV~\cite{Hayrapetyan_2025}, exploiting final states featuring electrons and muons.
In the present paper three separate processes are considered for $\PW\PW$ production: $\qqbar\to\PW\PW$, $\Pg\Pg\to\PW\PW$, and $\PH\to\PW\PW$. The last one is considered a background for this analysis. The expected $\PW\PW$ production cross section in proton-proton ($\Pp\Pp$) collisions at $\sqrt{s}= 13.6\TeV$ is $125.8 \pm 3.9\unit{pb}$, as computed at next-to-next-to-leading order (NNLO) in QCD and next-to-leading order (NLO) in EW corrections using \textsc{Matrix}~v2.1.0~\cite{Grazzini:2017mhc,Grazzini:2019jkl}. The uncertainty on this value is due to the QCD factorization and renormalization scales, as well as the statistical uncertainty on Monte Carlo (MC) integration. The $\Pg\Pg\to\PW\PW$ mechanism contributes about 3$\%$ of this value. The leading order (LO) diagrams for the various $\PW\PW$ production mechanisms are represented in Fig.~\ref{Fig:FeynmanDiagrams}.

This paper presents the first measurement of the $\PW\PW$ production cross section in the final state with one light lepton ($\Pell=\Pe,\PGm$) and one $\PGt$ lepton, reconstructed through its hadronic decays ($\tauh$). 
In a simultaneous fit, the measurement of the \ttbar cross section in the dilepton final state in the decay $\ttbar\to\Pell\PGn_\Pell\tauh\PGn_\PGt\PQb\PAQb$ is also performed. The simultaneous measurement allows a significant reduction of the impact of the \ttbar background to the \WW measurement, and achieves a precision approaching that of previous measurements in the $\WW\to\Pe\PGm$ channel. The \ttbar cross section has been measured at $13\TeV$ in dilepton final states containing one $\PGt$ lepton~\cite{ttbar-ltauh}. 
Significant progress has been made in the identification of \tauh candidates since then. 
A measurement of the \ttbar cross section has also been performed at $13.6\TeV$ exploiting events with one electron and a muon~\cite{CMS:2023qyl}. 
While this analysis features a more experimentally challenging final state, the luminosity sample used here is much larger, and the understanding of the systematic uncertainty has significantly improved.
The measured cross section is compared to the theoretical inclusive \ttbar cross section at $13.6\TeV$, which is $\sigma_{\ttbar}= 924\unit{pb}$ for a top quark mass of $172.5\GeV$. This value is calculated with the \TOPpp (v2.0) program to NNLO in perturbative QCD, including soft-gluon resummation at next-to-next-to-leading logarithmic order (as discussed in~\cite{Beneke_2012} and references therein). This value has an uncertainty of $^{+23}_{-33}\unit{pb}$ due to QCD factorization and renormalization scales and $\pm$23\unit{pb} due to the parton distribution functions (PDFs).

The measurements reported in this paper are performed using data collected in $\Pp\Pp$ collisions at $\sqrt{s} = 13.6\TeV$ in 2022--2023, corresponding to an integrated luminosity of $62\fbinv$.
Combining the channel with a \tauh candidate with the ``standard'' $\Pepm\PGmmp$ final state improves the overall sensitivity and expands the knowledge on final states including $\PGt$ leptons in the EW sector, probing the existence of possible BSM physics.
Additional BSM contributions may occur due a possible enhancement of the coupling to the $\PGt$ lepton, related to its larger mass. One example is provided by the $SU(2)_{l}\times SU(2)_{h}\times U(1)$ family models, where the first two light families of quarks and leptons transform according to the $SU(2)_{l}$ group and the third heavy family according to the $SU(2)_{h}$ group~\cite{Chiang:2009kb, Hayreter:2019dzc, Calabrese:2021lcz}. These models introduce a $\PW'$ particle, that couples mostly to third generation fermions, and would enhance the cross section for the final state under study.   
 
The most relevant backgrounds to \WW production in selected events with a light lepton and a \tauh candidate in the final state are from \ttbar, $\PW+$jet and QCD multijet processes, when a jet is incorrectly identified as a \tauh candidate (\eg nonprompt background), and from Drell--Yan (DY) production. The nonprompt background contribution is estimated using experimental data. A clean sample of \ttbar events can be constructed, thanks to the identification of jets originating from \PQb quarks (\PQb jets). The most relevant backgrounds for \ttbar production in the $\Pell\tauh\PQb\PAQb$ channel are represented by \ttbar production in the $\Pell+$jets decay channel, and by single top production.

To measure the signal and estimate the background contribution, events are categorized into five orthogonal regions to isolate contributions from different processes. The relative lepton charge and the number of \PQb jets are used as discriminating variables. A dedicated region to select DY events is also defined by requiring two isolated muons of opposite charge. Finally, the simultaneous measurement of $\PW\PW$ and \ttbar cross sections is performed, where the two processes are treated as separate signals.

The paper is organized as follows. 
After a brief description of the CMS detector and of the data and simulated samples in Section~\ref{sec:CMS_detector}, the object reconstruction and the event selection are detailed in Sections~\ref{sec:objects} and~\ref{sec:evselec}, respectively.
The estimation of the background and the analysis strategy are discussed in Section~\ref{sec:background}, followed by the description of the systematic uncertainties in Section~\ref{sec:systematics}.
Finally, the results of the inclusive \ttbar and $\PW\PW$ production cross section measurements are reported in Section~\ref{sec:xsec}, and the summary is given in Section~\ref{sec:summary}. Tabulated results are provided in the HEPData record for this analysis~\cite{HepData}.

\section{The CMS detector and simulated samples}
\label{sec:CMS_detector}

The central feature of the CMS apparatus is a superconducting solenoid of 6\unit{m} internal diameter, providing a magnetic field of 3.8\unit{T}. Within the solenoid volume are a silicon pixel and strip tracker, a lead tungstate crystal electromagnetic calorimeter (ECAL), and a brass and scintillator hadron calorimeter (HCAL), each composed of a barrel and two endcap sections. Forward calorimeters extend the pseudorapidity coverage provided by the barrel and endcap detectors. Muons are reconstructed in gas-ionization detectors embedded in the steel flux-return yoke outside the solenoid. More detailed descriptions of the CMS detector, together with a definition of the coordinate system used and the relevant kinematic variables, can be found in Refs.~\cite{CMS:2008xjf,CMS:2023gfb}. 
Events of interest are selected using a two-tiered trigger system. The first level (L1), composed of custom hardware processors, uses information from the calorimeters and muon detectors to select events at a rate of around 100\unit{kHz} within a fixed latency of 4\mus~\cite{CMS:2020cmk}. The second level, known as the high-level trigger (HLT), consists of a farm of processors running a version of the full event reconstruction software optimized for fast processing, and reduces the event rate to a few \unit{kHz} before data storage~\cite{CMS:2016ngn,CMS:2024aqx}.

Signal and background processes are simulated with multiple MC event generator packages. The production of $\WW$ events via \qqbar annihilation ($\qqbar \to\WW$) is generated at NLO precision with \POWHEG v2~\cite{Nason:2004rx,Frixione:2007vw,powheg:2010,Nason:2013ydw,Alioli:2008gx}, and the same applies to other diboson processes, \ttbar and $\cPqt\PW$ processes. The \WW production via gluon fusion ($\Pg\Pg \to \WW$) is generated at LO using the \MGvATNLO 2.9.9 generator~\cite{Alwall:2014hca,Alwall:2007fs,Frederix:2012ps,Artoisenet:2012st}, and its cross section is scaled up by a factor of 1.4, which accounts for the ratio between the NLO and the LO cross section~\cite{Caola:2016trd}. The production of Higgs bosons is generated with \POWHEG~\cite{Alioli:2008tz} and $\PH \to \WW$ decays are handled through \textsc{JHUGen}~v5.2.5~\cite{jhu2014,jhu2020}. Finally, all other background samples ($\PZ+$jets, $\PW+$jets, $\PZ\PGg$, $\PW\PGg$, $\ttbar\PW$, $\ttbar\PZ$, $\ttbar\WW$, $\PV\PV\PV$, where $\PV=\PW,\PZ$ and $\PV\PV\PGg$) are generated at NLO in QCD with the \MGvATNLO generator. 

All simulated samples make use of the NNPDF 3.1 NNLO~\cite{Ball:2017nwa} PDFs. The underlying event, parton showering, and hadronization are simulated using $\PYTHIA$ 8.306~\cite{Bierlich:2022pfr}. The modelling of the underlying event is performed using the CP5~\cite{Sirunyan:2019dfx} tune. All MC generated events are processed through a simulation of the CMS detector based on \GEANTfour~\cite{Agostinelli:2002hh} and are reconstructed with the same algorithms used for the data. Additional $\Pp\Pp$ interactions in the same and nearby bunch crossings, referred to as ``pileup", are also included in the simulation. The distribution of the number of pileup interactions in the simulation is adjusted to match the one observed in the data.

\section{Object reconstruction}
\label{sec:objects}

The CMS particle-flow (PF) algorithm~\cite{CMS:2017yfk} aims to reconstruct and identify each individual particle (photon, electron, muon, charged hadron, neutral hadron) in an event, with an optimized combination of information from the various elements of the CMS detector. The energy of photons is obtained from the ECAL measurement. The energy of electrons is determined from a combination of the electron momentum at the primary interaction vertex as determined by the tracker, the energy of the corresponding ECAL cluster, and the energy sum of all bremsstrahlung photons spatially compatible with originating from the electron track. The energy of muons is obtained from the curvature of the corresponding track. The energy of charged hadrons is determined from a combination of their momentum measured in the tracker and the matching of ECAL and HCAL energy deposits, corrected for the response function of the calorimeters to hadronic showers. Finally, the energy of neutral hadrons is obtained from the corresponding corrected ECAL and HCAL energies. The primary vertex (PV) is taken to be the vertex corresponding to the hardest scattering in the event, evaluated using tracking information alone, as described in Section 9.4.1 of Ref.~\cite{CMS-TDR-15-02}.

Electrons are reconstructed by associating a charged-particle track in the tracking detectors with compatible clusters of energy in the ECAL. For the signal regions, a ``tight'' working point (WP) of the multivariate analysis (MVA) algorithm including isolation described in~\cite{CMS:2020uim} is used, corresponding to an estimated $80 \%$ efficiency on prompt electrons. An orthogonal ``loose'' electron category is defined for electrons failing the isolation MVA, but passing a looser 90$\%$ efficiency WP of the MVA that does not include isolation. These electrons are used to estimate nonprompt contributions from QCD multijet processes, as detailed in Section~\ref{sec:background}.

Muons are reconstructed by associating a track in the tracking detectors with one in the muon system. The medium muon identification described in~\cite{Sirunyan:2018fpa} is adopted. The muon isolation variable $I$ is defined as the scalar \pt sum over additional PF candidates associated with the primary vertex in a cone of radius $\Delta R=\sqrt{(\Delta\eta)^{2}+(\Delta\phi)^{2}}=0.4$ centred on the muon~\cite{Sirunyan:2018egh}, where $\eta$ is the pseudorapidity and $\phi$ the azimuthal angle. For muons that enter the signal regions, a tight isolation requirement is imposed, meaning $I$ has to be smaller than 15\% of the muon's \pt. Muons that fail this isolation requirement, but pass a much looser one ($I<40\%$ of the muon's \pt), are defined as ``loose'' and used to estimate nonprompt-background contributions from QCD jets.   
Finally, for both electrons and muons, a ``veto'' identification is defined by requiring $\pt > 10\GeV$ and $\abs{\eta} < 2.5~(2.4)$ for electrons (muons), and used to reject events that feature additional leptons.

For each event, hadronic jets are clustered from these reconstructed particles using the infrared- and collinear-safe anti-\kt algorithm~\cite{Cacciari:2008gp, Cacciari:2011ma} with a distance parameter of 0.4. Jet momentum is determined as the vectorial sum of all particle momenta in the jet, and is found from simulation to be, on average, within 5 to 10\% of the true momentum over the entire \pt spectrum and detector acceptance. Additional pileup interactions can contribute additional tracks and calorimetric energy depositions to the jet momentum. The pileup-per-particle identification algorithm (PUPPI)~\cite{Sirunyan:2020foa,Bertolini:2014bba} is used to mitigate the effect of pileup at the reconstructed-particle level, making use of local shape information, event pileup properties, and tracking information. A local shape variable is defined, which distinguishes between collinear and soft diffuse distributions of other particles surrounding the particle under consideration. The former is attributed to particles originating from the hard scatter and the latter to particles originating from pileup interactions. Charged particles identified to be originating from pileup vertices are discarded. For each neutral particle, a local shape variable is computed using the surrounding charged particles compatible with the PV within the tracker acceptance ($\abs{\eta} < 2.5$), and using both charged and neutral particles in the region outside of the tracker coverage. The momenta of the neutral particles are then rescaled according to their probability to originate from the PV deduced from the local shape variable, superseding the need for jet-based pileup corrections~\cite{Sirunyan:2020foa}. Jet energy corrections are derived from simulation to bring the measured response of jets to that of particle-level jets on average. In situ measurements of the momentum balance in dijet, $\text{photon} + \text{jet}$, $\PZ + \text{jet}$, and multijet events are used to account for any residual differences in the jet energy scale between data and simulation~\cite{CMS:2016lmd}. The jet energy resolution amounts typically to 15--20\% at 30\GeV and 10\% at 100\GeV. Additional selection criteria are applied to each jet to remove jets potentially dominated by anomalous contributions from various subdetector components or reconstruction failures~\cite{CMS-PAS-JME-10-003}. Jets are rejected if found within $\Delta R < 0.4$ of one of the charged leptons in the event.

{\tolerance=1200
Hadronic \PGt lepton decays are reconstructed from jets, using the hadrons-plus-strips algorithm~\cite{CMS:2018jrd} which combines one or three tracks with energy deposits in the calorimeters to identify the \tauh decay modes. Neutral pions are reconstructed as strips with dynamic size in $\eta$-$\phi$ from reconstructed electrons and photons, where the strip size varies as a function of the $\pt$ of the electron or photon candidate.
To distinguish genuine \tauh decays from jets originating from the hadronization of quarks or gluons, and from electrons, or muons, the \textsc{DeepTau} algorithm is used~\cite{CMS:2022prd}, in version 2.5~\cite{Hayrapetyan_2025_2}, which improves the discrimination performance and reduces differences in performance between data and simulation. Information from all individual reconstructed particles near the \tauh axis is combined with properties of the $\tauh$ candidate and the event. The rate of a jet to be misidentified as \tauh by the \textsc{DeepTau} algorithm depends on the \pt and quark flavour of the jet; in simulated events from \PZ boson production in association with jets it has been estimated to be 0.14\% for a genuine \tauh identification efficiency of 50\%~\cite{CMS-DP-2025-073}. The misidentification rate for electrons (muons) is 0.10 (0.09)\% for a genuine \tauh identification efficiency of 80 (99.5)\%. These efficiencies correspond to the WPs used in this analysis for the discriminators against jets, electrons, and muons. 
\par}

Jets originating from $\PQb$ quarks are identified through a dedicated multivariate algorithm, called \textsc{DeepJet}~\cite{CMS:2016lmd}. This procedure, referred to as ``\PQb tagging'', is applied to jets with $\pt > 20\GeV$ and $\abs{\eta} < 2.5$ that pass tight jet identification selections. The threshold chosen to select jets as $\PQb$ tagged corresponds to a ``loose'' WP, designed to have a mistag rate of 10\% for light-flavoured quark (\ie not \PQb or \PQc quark) or gluon jets. This WP corresponds to an efficiency of about 90--95$\%$ for \PQb jets and 50--60$\%$ for \PQc jets. This choice maximizes the signal purity for $\PW\PW$-like events, where \PQb-tagged jets are vetoed.

The missing transverse momentum vector \ptvecmiss is computed as the negative vector sum of the transverse momenta of all the PF candidates in an event, and its magnitude is denoted as \ptmiss~\cite{CMS:2019ctu}. The \ptvecmiss is modified to account for corrections to the energy scale of the reconstructed jets in the event. The PUPPI algorithm is applied to reduce the pileup dependence of the \ptvecmiss observable. The \ptvecmiss is computed from the PF candidates weighted by their probability to originate from the PV~\cite{CMS:2019ctu}. Anomalous high-\ptmiss events can be due to a variety of reconstruction failures, detector malfunctions or noncollision backgrounds. Such events are rejected by event filters that are designed to identify more than 85--90\% of the spurious high-\ptmiss events with a mistagging rate less than 0.1\%~\cite{CMS:2019ctu}.

\section{Event selection}
\label{sec:evselec}

To measure the cross section of $\PW\PW$ and \ttbar production, four orthogonal regions are selected by requiring the presence of one light lepton (either electron or muon) and one \tauh candidate: $\PW\PW$, 1$\PQb$, 2$\PQb$, and same-sign (SS).
They are separated based on the relative lepton charge and the number of $\PQb$-tagged jets.
One additional region is defined to estimate the contribution from DY processes. All regions are used for both cross section measurements.

The DY region is defined by selecting events with two opposite-sign muons around the $\PZ$ boson mass peak, $70<m_{\PGm\PGm}<110\GeV$. The leading muon is required to have $\pt > 30\GeV$, with the subleading muon having $\pt > 25\GeV$. The separation between the two muons must be $\Delta R > 0.4$. Events are selected online by a single-muon trigger, which selects events with at least one isolated muon with $\pt > 24\GeV$. No $\PQb$ tagging selection is applied in this region, in order to avoid uncertainties given by the $\PQb$ tagging efficiency. 

All events, with the exception of the DY region, are required to feature one \tauh candidate and one light lepton in the final state, separated by $\Delta R > 0.4$. The visible invariant mass of the $\Pell\tauh$ system \mvis is required to be larger than 100\GeV. The light lepton in the final state is required to have $\pt > 30\GeV$, whereas the requirement on the $\tauh$ candidate $\pt$ is to exceed 25\GeV. 
In the e\tauh final state, events are selected online by a single-electron trigger, which requires the presence of one isolated electron with $\pt > 30\GeV$ and tight identification requirements. In the $\Pgm\tauh$ final state, events are selected through the same single-muon trigger used for the DY region.

The $\PW\PW$ region selects events where the \tauh candidate and the light lepton have opposite charges, and no jet is $\PQb$ tagged. Three additional regions are defined to select samples enriched with \ttbar and nonprompt background processes, and to reduce the impact of systematic uncertainties. 
The 1$\PQb$ region consists of events in which the \tauh and the light lepton have opposite charges, and exactly one jet is identified as coming from a $\PQb$ quark. The 2$\PQb$ region is identical, except $\geq$2 jets are \PQb tagged. A SS region is also defined, where no jets are $\PQb$ tagged and the leptons are required to have the same charge.

In all regions, events are vetoed if additional loose leptons are present in the event. For electrons and muons, this is implemented as a veto on any other lepton with $\pt > 10\GeV$. The event is also vetoed if an additional \tauh candidate passes the selection, but with a looser signal efficiency for the discriminator against jets of 80\%.  
All regions are mutually orthogonal by construction.
A summary of the event selection is given in Table~\ref{Tab:evselec}.

\begin{table}[htbp]
\centering
\caption{Summary of the event requirements in the five regions.~\label{Tab:evselec}}
\begin{tabular}{lccccc}
{Region} & {$\PW\PW$} & {1$\PQb$} & {2$\PQb$} & {SS} & {DY} \\
\hline
Number of $\Pe/\Pgm$ & 1 & 1 & 1 & 1 & 2\\
$\pt \text{ of leading } (\Pe/\Pgm) \ [\GeVns{}]$ & ${>}30$ & ${>}30$ & ${>}30$ & ${>}30$ & ${>}30$\\
$\pt \text{ of subleading } \Pgm \ [\GeVns{}]$ & \NA & \NA & \NA & \NA & ${>}25$\\
Number of $\tauh$ candidates & 1 & 1 & 1 & 1 & 0\\
$\pt \ (\tauh) \ [\GeVns{}]$ & ${>}25$ & ${>}25$ & ${>}25$ & ${>}25$ & \NA\\
Additional leptons & 0 & 0 & 0 & 0 & 0\\
Relative lepton charge & \multicolumn{3}{c}{opposite} & same & opposite\\
$\mvis [\GeVns{}]$ & \multicolumn{4}{c}{${>} 100 $} & $70 <m_{\Pgm\Pgm}< $110\\
Number of $\PQb$ tags & 0 & 1 & ${\geq}2$ & 0 & \NA\\
\end{tabular}
\end{table}

\section{Background estimation and analysis strategy}
\label{sec:background}

The main background in the analysis is represented by nonprompt leptons, particularly in the case of $\tauh$ objects. Nonprompt leptons are defined as objects that are reconstructed as leptons originating in the hard scattering, but are instead coming from sequential decays, pileup, or misidentified objects. They are produced mainly by QCD-mediated multijet, associated $\PW+$jet, DY, and \ttbar production, where one of the top quarks decays hadronically. In DY, nonprompt leptons can originate from sequential decays of $\PGt$ leptons, from light leptons being misreconstructed as \tauh candidates, or from jets misidentified as \tauh candidates, where one light lepton escapes detection. 
While simulation is considered reliable for the DY and \ttbar processes due to a good agreement between data and prediction, the contributions of the nonprompt-lepton background from $\PW+$jet and QCD multijet processes are estimated from data, using the ``pass-fail'' method~\cite{fake2014}. Nonprompt light leptons are expected to contribute mostly in QCD multijet production, where the \tauh candidate is also nonprompt. Therefore, accounting for the effect of nonprompt \tauh candidates is sufficient to get a reliable estimation of this background. A ``loose-tight'' control sample is defined, consisting of events where one object (electron or muon) passes the selection, whereas the \tauh fails the tight selection, but passes a looser one. The looser selection corresponds to a signal efficiency of 80\%, instead of the 50\% of the tight selection.

The efficiency $\epsilon_{\text{pass}}$ for a jet that satisfies the loose \tauh requirements to also pass the tight selection is determined using independent samples, dominated by events with nonprompt leptons. This efficiency will be referred to as ``misidentification rate'' (MR) from now on.
The MRs, parametrized by the \tauh candidate \pt, are then used to weight the events in the pass-fail sample by ${\epsilon_{\text{pass}}}/(1 -\epsilon_{\text{pass}})$. The resulting contribution is the estimation of the nonprompt-lepton background in the signal regions used in the fit.

Two control regions (CRs) are defined to determine the values of the MRs: the ``QCD-enriched'' CR and the ``$\PW+$jet-enriched'' CR. The former is defined with the same selections as the SS region (Table~\ref{Tab:evselec}), except that the light lepton only passes the ``loose'' selection, defined in Sec.~\ref{sec:objects}. Since the object fails the isolation criteria, this results in a sample dominated by multijet production. The latter is defined with the same selection as the $\PW\PW$ region, except the visible mass requirement, which is inverted ($\mvis<100\GeV$). 
The residual QCD multijet contribution expected in the $\PW+$jet-enriched CR is subtracted by assigning the difference between data and simulation (including $\PW$+jet) as coming from QCD multijet processes, and applying the previously obtained QCD MRs to these events.

For both the QCD- and $\PW+$jet-enriched CRs, a contribution from prompt $\PGt$ leptons as well as from DY and $\Pell+$jets \ttbar decays is expected. To account for this, 
the events passing the selection in the $\PW+$jet and QCD CRs, respectively,  estimated from the simulated samples are subtracted from both the numerator and denominator when computing the MRs. The MRs derived in this way are split by final state ($\Pe\tauh$, $\Pgm\tauh$), as well as by year. The MRs are binned in \pt and interpolated with a linear spline function, and the resulting values typically range between 0.1 and 0.3. The $\PW+$jet contribution features higher MRs than QCD contribution, due to quark-initiated jets resembling a \tauh candidate more than gluon-initiated jets. 

For each event that only passes the loose tau selection, the final weight that is applied is ${\epsilon'_{\text{pass}}}/(1 -\epsilon'_{\text{pass}})$, where $\epsilon'_{\text{pass}}$ is the weighted average of the $\PW+$jet ($\epsilon_{\PW+\text{jet}}$) and QCD ($\epsilon_\mathrm{QCD}$) MRs according to their expected fractional contribution ($f_{\PW+\text{jet}}$ and $f_\mathrm{QCD}$ respectively) : $\epsilon'_{\text{pass}}=f_\mathrm{QCD}\,\epsilon_\mathrm{QCD}+f_{\PW+\text{jet}}\,\epsilon_{\PW+\text{jet}}$. The expected fractions of $\PW+$jet contributions are computed as the ratio between events predicted by the $\PW+$jet MC simulation and the difference between data and prediction from other processes, in the ``pass-fail'' control sample. The QCD fraction is assumed to be the complementary fraction. The fractions of $\PW+$jet contributions estimated this way heavily depend on the region. In the $\PW\PW$ region, $\PW+$jet is expected to account for ${>}90\%$ of nonprompt-background contributions, whereas QCD components are more relevant in regions with $\PQb$ tags and in the SS region.

Additional backgrounds are represented by processes that can generate a final state with one prompt $\tauh$ candidate, and one prompt light lepton. Included in this category are additional diboson processes ($\PV\PZ$), triboson processes ($\PV\PV\PV$ and $\PV\PV\PGg$), single $\PQt$ production, $\PV\upgamma$ and Higgs boson production. Multiboson processes are reduced by vetoing additional leptons, but are still expected to contribute a handful of events. Single top quark production is a relevant background particularly in the regions that include $\PQb$-tagged jets (1$\PQb$ and 2$\PQb$). Other backgrounds are included in the statistical fit, but have a very small impact.

In order to be considered as signal, $\PW\PW$ and \ttbar events are required to feature a $\PGt$ lepton and a light lepton from direct \PW boson decays at the generator level. Events that do not pass this selection, including $\PW\PW\to\PGt^{+}\PGt^{-}\PGnGt\PAGnGt$ and $\ttbar\to\PGt^{+}\PGt^{-}\PGnGt\PAGnGt\PQb\PAQb$ events, are treated as background.

Because of the large backgrounds induced by nonprompt processes, a boosted decision tree (BDT) is trained to discriminate between $\PW\PW$ and background processes in the $\PW\PW$ region, using the \textsc{tmva}~\cite{Hocker:2007ht} package. The BDT is trained using 11 kinematic variables, that include information about the reconstructed leptons and \ptmiss. The inputs to the BDT are:

\begin{itemize}
    \item the scalar \pt sum of the reconstructed leptons: $\pttauh+\ptell$,
    \item the scalar \pt difference of the reconstructed leptons: $\pttauh-\ptell$,
    \item the visible invariant mass of the $\Pell\tauh$ system: \mvis,
    \item the absolute pseudorapidity of the \tauh object,
    \item the $\Delta R$ distance between the leptons,
    \item $\ptmiss$,
    \item the transverse mass of $\Pell$ and \ptmiss, defined as $m_{\mathrm{T}}(\Pell,\ptmiss)=\sqrt{\smash[b]{2\ptell\ptmiss(1-\cos{\Delta\phi})}}$, where $\Delta\phi$ is the azimuthal angle between $\Pell$ and \ptmiss,
    \item the transverse mass of $\tauh$ and \ptmiss, analogous to the previous one,
    \item the vectorial sum of transverse momenta: $\abs{\vec{p}_{\mathrm{T}}^{\tauh} + \vec{p}_{\mathrm{T}}^\Pell + \ptvecmiss}$,
    \item the transverse mass of the $\Pell\tauh$ system with \ptmiss:\\ 
   $\moneT= \sqrt{\bigl(\sqrt{\smash[b]{\mvis^2 + {\pt^{2}}_{\Pell\tauh}}} + \ptmiss\bigr)^2 - \abs{ \ptltauh + \ptvecmiss}^2}$, defined in Ref.~\cite{Barr_2011}, where ${\pt}_{\Pell\tauh}$ is the \pt of the $\Pell \tauh$ system,
    \item the transverse mass of the system assuming it is originating from a system with zero mass: $\mcircone = \sqrt{\smash[b]{({\pttauh} + {\ptell} + \ptmiss)^2 - \abs{\ptltauh + \ptvecmiss}^2}}$, defined in Ref.~\cite{Barr_2011}.
    
\end{itemize}

The inputs that show the highest importance are the scalar \pt sum of the reconstructed leptons and the transverse mass of $\tauh$ and \ptmiss.

\begin{figure}[htbp]
\centering
\includegraphics[width=0.49\textwidth]{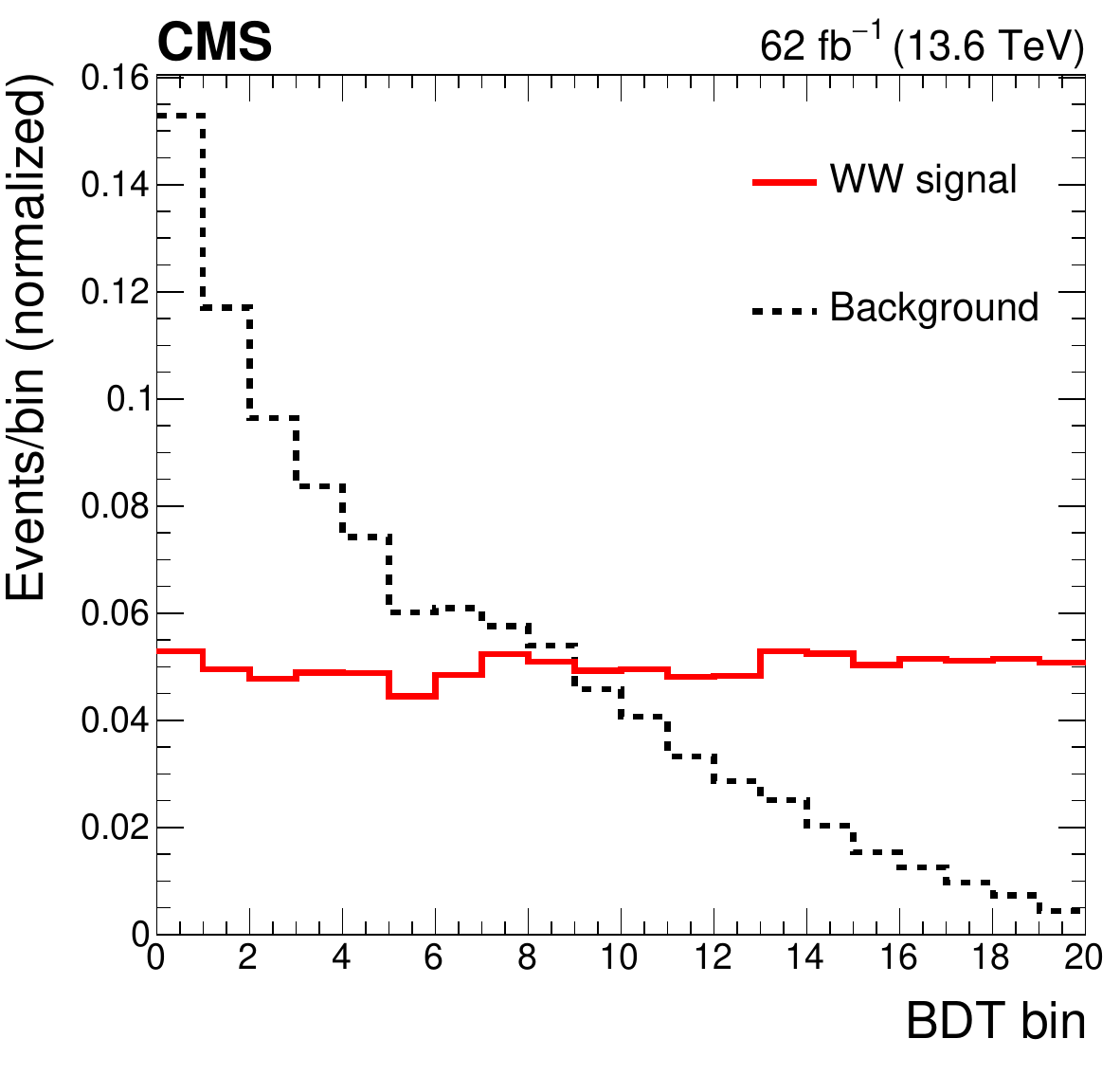}
\caption{BDT discriminator output distribution for WW signal and background, with both normalized to unity. The BDT score distribution is rebinned to have roughly the same amount of signal events in each bin.~\label{Fig:BDTperformance}}

\end{figure}

The output of the BDT response is rebinned, in order to construct 20 bins with roughly the same amount of expected signal events. Figure~\ref{Fig:BDTperformance} shows the BDT output distribution for \WW signal and background where both are normalized to unity, to better highlight the discrimination power.

\begin{figure}[htbp]
\centering
\includegraphics[width=0.49\textwidth]{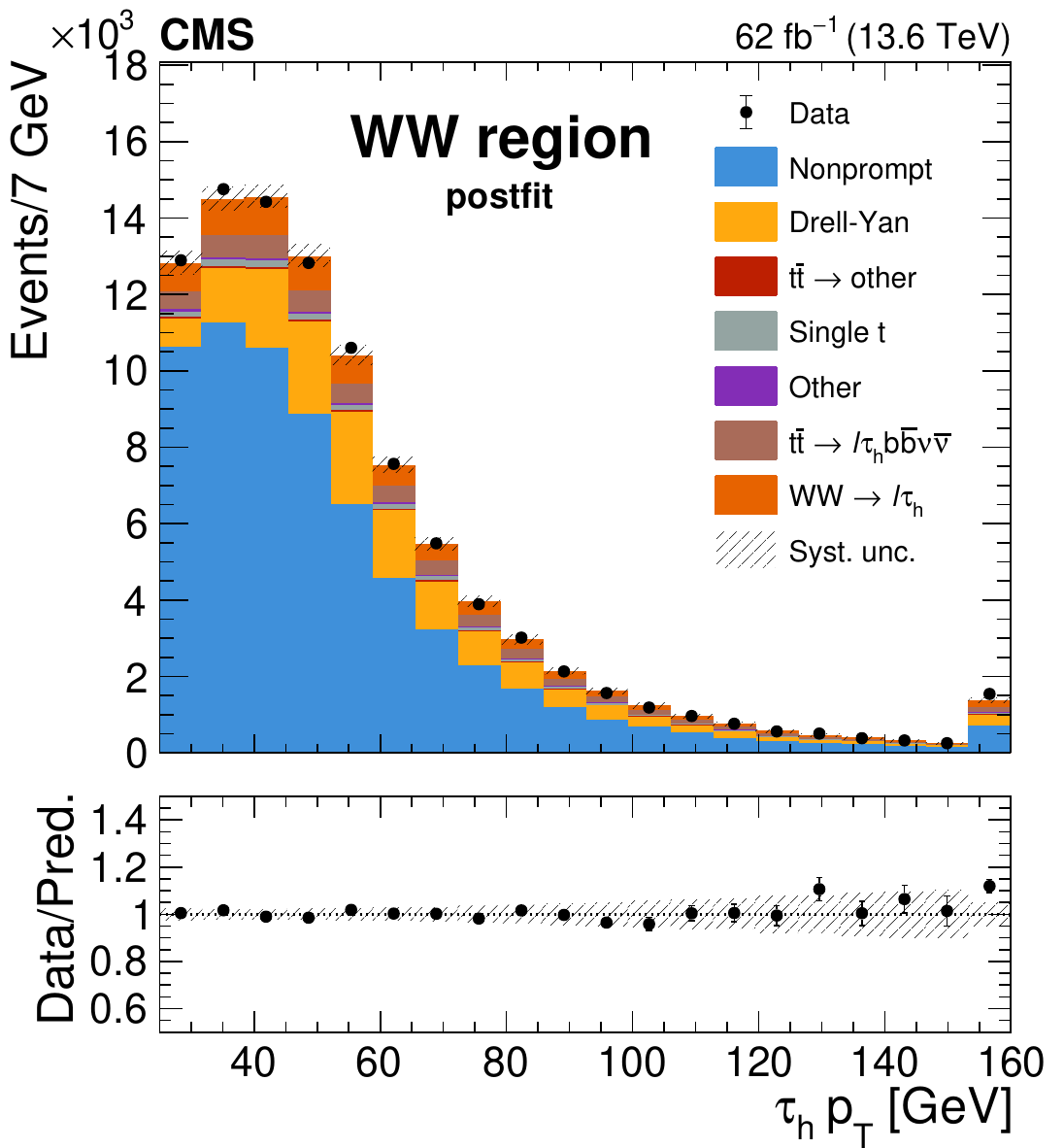}
\includegraphics[width=0.49\textwidth]{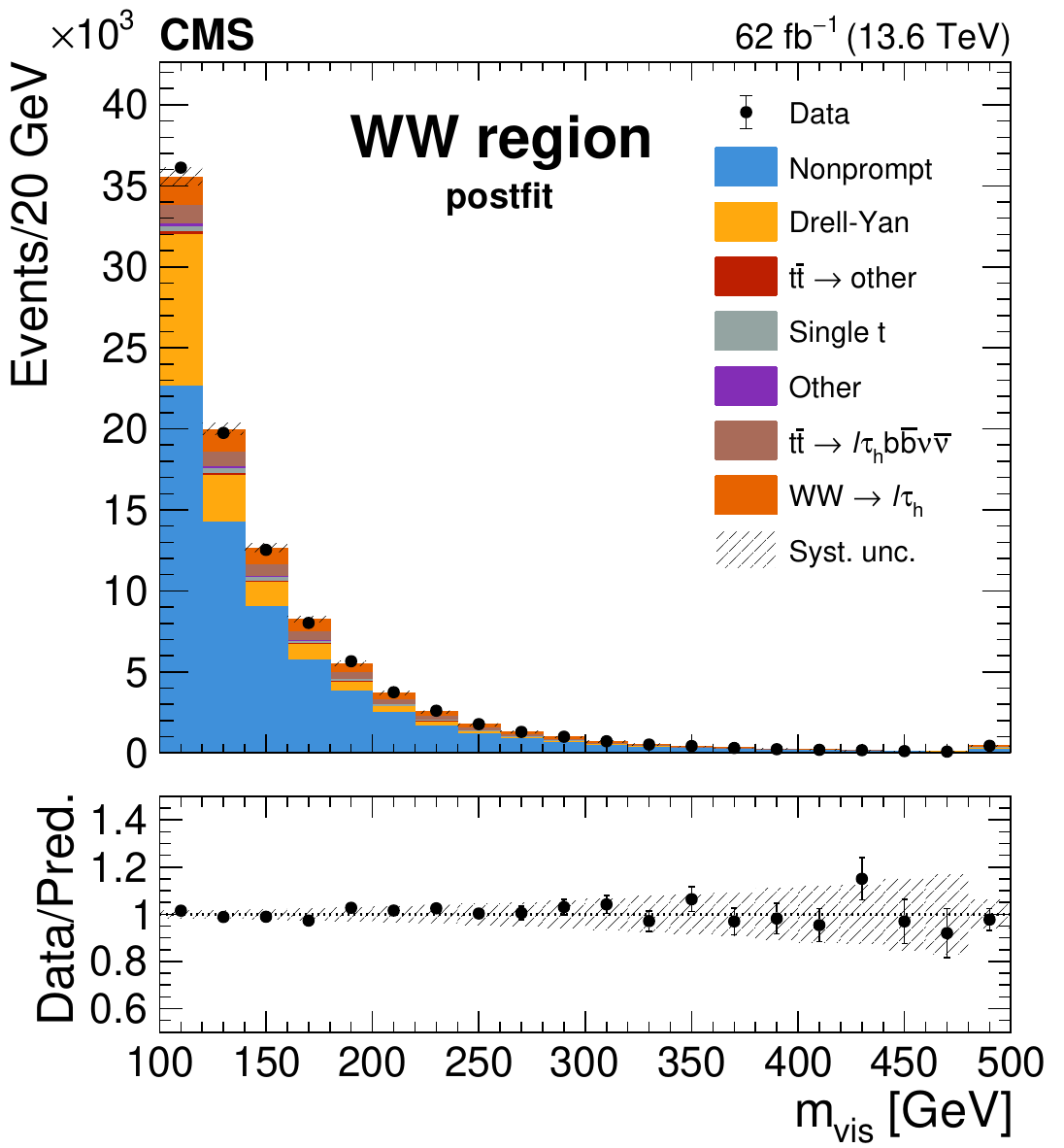} \\
\includegraphics[width=0.49\textwidth]{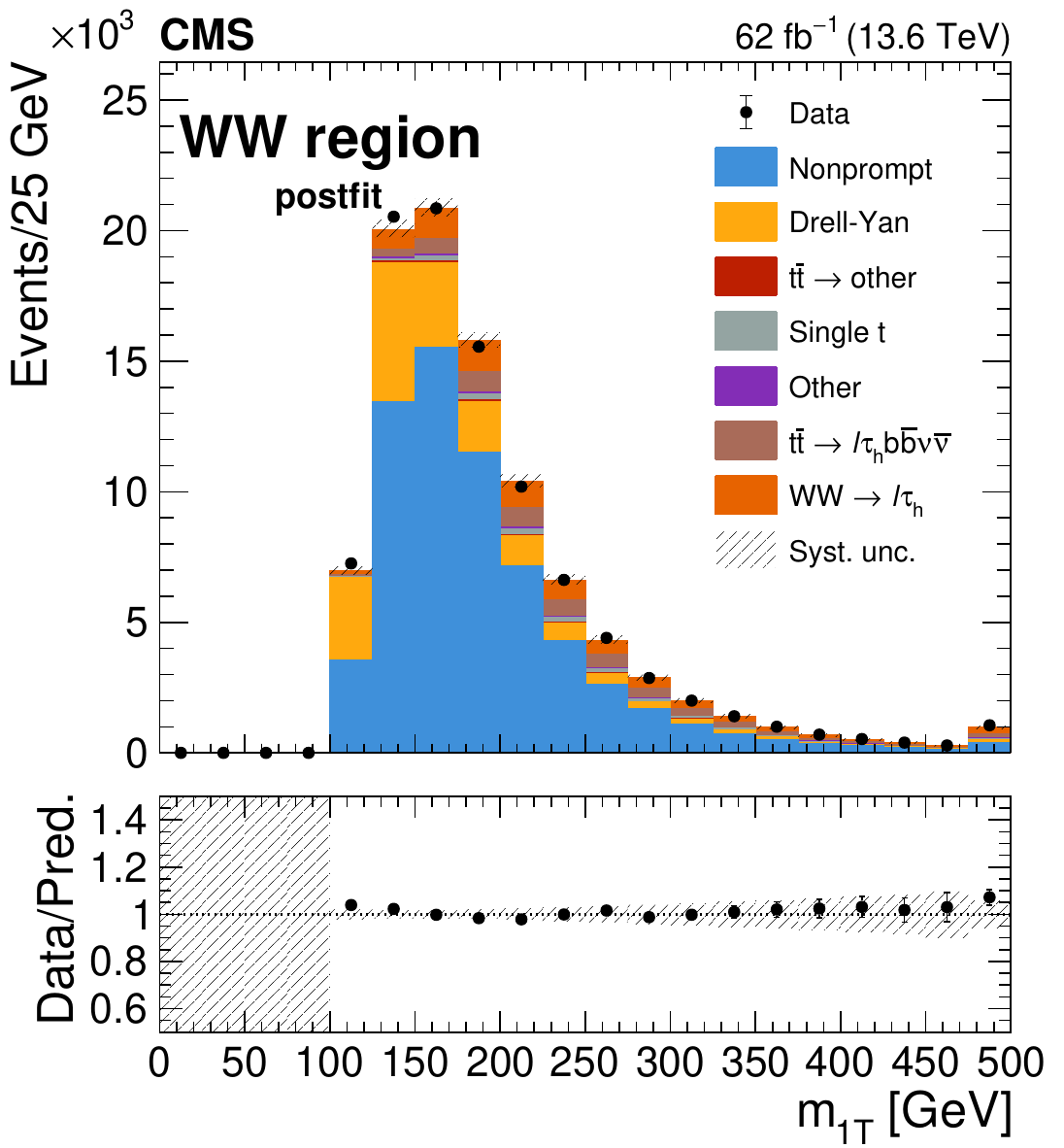}
\includegraphics[width=0.49\textwidth]{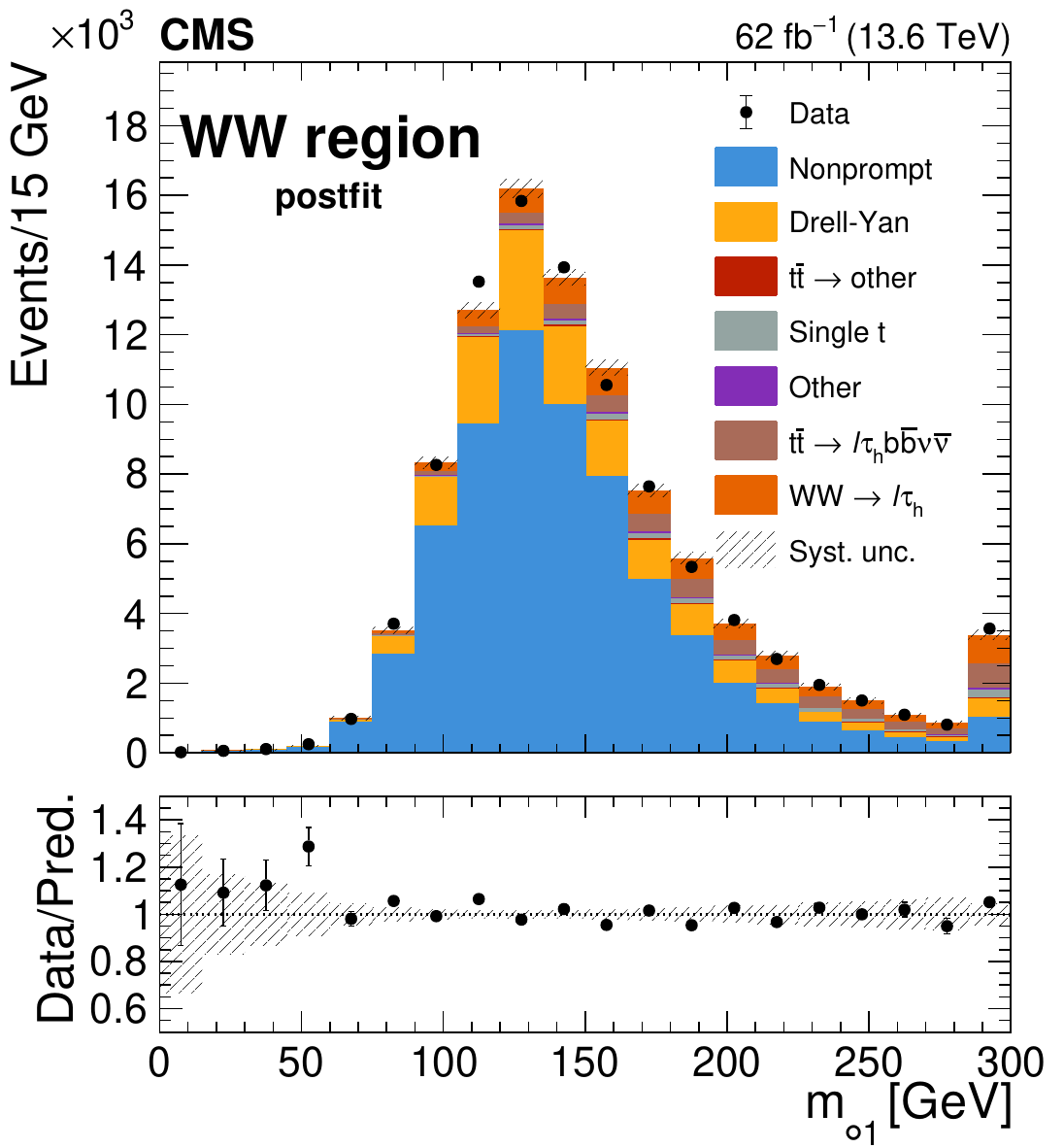}
\caption{Signal and background postfit distributions for data and predictions in the $\PW\PW$ region: \tauh \pt (upper left), \mvis (upper right), $\moneT$ (lower left), and \mcircone (lower right). The ``Other'' category includes $\PV\PV$, $\PV\PV\PV$, $\PV\PGg$, $\PV\PV\PGg$, and Higgs boson backgrounds. The shaded areas represent the full systematic uncertainty, whereas the vertical bars represent the statistical uncertainty on the data. The last bins include the overflow events. The lower panels show the ratio between data and prediction.
\label{Fig:kin_WWSR}}

\end{figure}

The data and the sum of estimated signal and backgrounds 
of some of the relevant kinematical distributions are compared in the $\PW\PW$ region in Fig.~\ref{Fig:kin_WWSR}.

\section{Systematic uncertainties}
\label{sec:systematics}

Experimental and theoretical systematic uncertainties in the signal and background modelling impact the shapes and the overall normalization of the processes and, in many cases, also impact the kinematic distributions which ultimately have an effect on the signal normalization. They are introduced as nuisance parameters in the fit, described in Section~\ref{sec:xsec}.

Higher-order QCD contributions that are not included in the process generation give rise to uncertainties in the theoretical prediction. These uncertainties are estimated by independently varying the renormalization and factorization scales at the matrix element level by factors of 2 and
0.5 relative to the nominal values. The impact of these uncertainties is considered uncorrelated between different physics processes.

Simulated samples are generated using a default PDF set, as mentioned in Section~\ref{sec:CMS_detector}. Event weights, corresponding to the 100 PDF alternative set members are used to evaluate the PDF systematic uncertainties according to the procedure recommended by the PDF4LHC group~\cite{Ball_2022}.

The uncertainty given by the matching of the matrix element to the parton shower is estimated by shifting the $h_{\mathrm{damp}}$ parameter in \POWHEG, which regulates the damping of real emissions in
the NLO calculations, up and down, as described in Ref.~\cite{CMS:TOP-16-021}. 
The nominal value is 250\GeV~\cite{ATLAS:2861366}, with up and down 
variations of 418\GeV and 158\GeV, respectively~\cite{Sirunyan:2019dfx}. 

Top quark pair events are also affected by an additional uncertainty, which is related to a mismatch between the top quark \pt spectrum observed in simulation and in previous measurements~\cite{CMS:2016oae,CMS:2015rld,CMS:2015auz}. This issue is understood to be caused mostly by the missing higher-order calculations. To account for this, scale factors (SFs) are derived by comparing the generated-level distributions of the top quark \pt at NNLO in perturbative QCD accuracy including NLO electroweak corrections~\cite{Czakon:2017wor} with the NLO in perturbative QCD \POWHEG \textsc{BOX} calculations~\cite{powheg:2010}.
As those SFs were obtained for pp collisions at 13\TeV, an additional SF is derived to extrapolate this method to $13.6\TeV$. The nominal \ttbar events are corrected with these weights, and the uncertainty is taken as the difference between corrected and uncorrected shapes, symmetrized.

Another theoretical uncertainty affecting simulated samples is due to parton shower modelling. This effect is split into initial-state radiation (ISR) and final-state radiation (FSR) and considered to be uncorrelated depending on the physical process.

The overall normalization of the DY background processes is constrained by the DY region, and a global systematic uncertainty of 2$\%$ is applied to it. This value corresponds to the largest difference in the normalization observed between data and simulation. This uncertainty is fully correlated between different regions and data-taking years.

For the data recorded in 2022 (2023), the uncertainty in the integrated luminosity is estimated to be 1.4$\%$ (1.3\%)~\cite{CMS-PAS-LUM-22-001}. 
The uncertainty given by the modelling of pileup interactions is evaluated by varying the total inelastic $\Pp\Pp$ cross section (69.2~mb) by $\pm 4.6\%$~\cite{CMS:2018mlc}.

Uncertainties in $\PQb$ tagging and mistagging data-to-simulation SFs are applied to the tagging efficiencies used in simulated samples, and implemented in the statistical fit. These uncertainties depend on the flavour of the originating jet ($\PQb$, $\PQc$ or light), and feature different sources that impact the determination of these SFs. The uncertainties for light-flavoured and gluon jets are fully correlated between eras, whereas the uncertainties for $\PQb$ and $\PQc$ flavour jets have both correlated and uncorrelated components.

Data-to-simulation SFs for trigger efficiency are measured in control samples selected with orthogonal trigger requirements to the ones applied for this analysis. The systematic uncertainty due to the trigger efficiency is obtained by shifting the nominal values of the trigger SFs by their uncertainties.

In simulated events, reconstructed four-momenta of all of the jets are simultaneously varied according to the $\eta$- and \pt-dependent uncertainties in the jet energy scale; they are considered correlated between the data-taking years. These variations are then propagated to the \ptmiss. Moreover, to properly evaluate the systematic effect due to differences in the jet energy resolution between data and simulation, smearing is also applied to the latter by varying the jet resolutions according to their uncertainties.

Systematic uncertainties related to uncertainties affecting unclustered energy in the calorimeters are included in the fit as an effect on the reconstructed \ptmiss.

Differences between electron and muon reconstruction, identification and isolation efficiencies in data and simulation are corrected through dedicated SFs. These SFs were obtained using $Z\to\ell\ell$ events in the $\PZ$ boson mass peak, and the uncertainties in their determination is propagated as a systematic uncertainty. Additionally, uncertainties in the energy scale of electrons and muons are propagated to the fit.

Uncertainties related to the $\PGt$ lepton identification data-to-simulation SFs~\cite{CMS:2018jrd} induce a systematic effect on the expected signal and background distributions. Their impact is evaluated following a procedure similar to the one applied for the light-lepton systematic uncertainties. Uncertainties in the $\tauh$ energy scale are similarly taken into account. Both sources are considered uncorrelated over the years, as the leading source of uncertainty in the determination of the SFs is statistical. 

Uncertainties in the fit parameters associated with the nonprompt misidentification rates are propagated to the statistical fit. Additionally, the uncertainty in the $\PW+$jet fractions of nonprompt events carries a systematic uncertainty in the fit, evaluated by shifting the fractions up and down. Finally, we also include an additional uncertainty of 10$\%$ that takes into account all the possible uncertainties related to the estimate of the nonprompt-background contribution. The 10$\%$ value was chosen to reflect the largest disagreement between data and prediction observed in prefit distributions. This nuisance is considered uncorrelated between years and final states, as to allow the fit more freedom regarding nonprompt process normalization.

For the signal and background processes estimated from simulation, the available size of the simulated samples limits the precision of the modelling and is therefore taken as a systematic uncertainty applied to each bin of the corresponding distribution. The same is true for the limited event count of the loose-tight region used to extrapolate nonprompt backgrounds to the signal region.

The relevant systematic uncertainties in the signal strength as extracted from the maximum likelihood fit are summarized in Table~\ref{Tab:WWttsysts} for the $\PW\PW$ and \ttbar processes. The impact of each type of uncertainty is estimated by sequential freezing of the uncertainty sources in the fit. Systematic uncertainties are found to be the dominating source of uncertainty, especially for the \ttbar cross section measurement.

\begin{table}[htbp]
  \caption{List of sources of uncertainty in the signal strengths ($\mu$) for the $\PW\PW$ and \ttbar processes. Their impact ($\Delta\mu$) is evaluated through sequential freezing of the uncertainty sources.
  \label{Tab:WWttsysts}}
\centering
  \begin{tabular}{lcc}
{Source}  &  ${\Delta\mu}$ {(WW) [\%]} & ${\Delta\mu}$ {(\ttbar) [\%]} \\
\hline
\tauh identification & 2.4 & 1.9 \\
Luminosity and pileup & 0.9 & 0.3 \\
Light leptons ($\Pe, \PGm$) & 0.6 & 0.4 \\
Light-flavour jets & 0.2 & 0.2 \\
$\PQb$ tagging & 4.6 & 1.3 \\
Nonprompt background & 2.8 & 0.5 \\
Limited sample size & 5.0 & 0.4 \\
Theory & 3.0 & 2.7 \\[\cmsTabSkip] 
Systematic total & 8.3 & 3.5 \\
Statistical & 4.5 & 0.6 \\[\cmsTabSkip] 
{Total} & {9.4} & {3.6} \\
  \end{tabular}
\end{table}

\section{Cross section measurements}
\label{sec:xsec}

The statistical analysis is implemented with a maximum likelihood fit to extract the signal strength---the ratio of the signal yield observed to that predicted by the SM---exploiting Wilks's theorem~\cite{Wilks:1938dza}. All of the statistical fits are performed using the CMS statistical analysis tool \textsc{Combine}~\cite{CMS:2024onh}, which is based on the \textsc{RooFit}~\cite{Verkerke:2003ir} and \textsc{RooStats}~\cite{Moneta:2010pm} frameworks.

A simultaneous fit of $\PW\PW$ and \ttbar cross sections is performed.
The two processes are treated as two separate signals and are free to float to the best fit value without constraints.
Table~\ref{Tab:yields} summarizes the observed postfit yields for each process, across all fit regions. 
The cross sections are extracted from the data using a maximum likelihood fit to the rebinned BDT discriminator output distribution in the $\PW\PW$ region, dimuon invariant mass ($m_{\PGm\PGm}$) for DY, and \mvis in the other regions, as defined in Section~\ref{sec:evselec}. 

The signal strength ($\mu$) fitted value is expected to be close to unity if the SM is valid, and the measured cross section is the product of the signal strength multiplied by the theoretical cross section. In order to scale the measured signal strength to the inclusive cross section, the branching fraction of the leptonic W boson decays for any lepton flavour is assumed to be $\mathcal{B}(\PWp\to \Pellp\PGn)=(10.86\pm0.09)\%$~\cite{ParticleDataGroup:2026mpi}. All uncertainties in signal and background modelling are considered as nuisance parameters in the fit. Table~\ref{Tab:xsections} details the results of the fit. In the maximum likelihood fit, the $\Pe\tauh$ and $\PGm\tauh$ final states are fitted separately for each data-taking year. The observed cross sections are $144^{+12}_{-12}\unit{pb}$ for $\WW$ production and $908^{+33}_{-33}\unit{pb}$  for \ttbar production. Both are found to be compatible with the SM predictions, of $125.8 \pm 3.9\unit{pb}$  and $924^{+32}_{-40}\unit{pb}$  respectively. A factor $\sim2$ improvement in the precision is achieved compared to past measurements of the \ttbar cross section in final states with one \tauh candidate~\cite{ttbar-ltauh}. The measured \ttbar cross section is consistent with the past measurement at $13.6\TeV$, obtained using the $\Pe\PGm$ channel, which is $881\pm30\unit{pb}$ ~\cite{CMS:2023qyl}. While the study reported here employs a larger data sample, achieving a precision that is competitive with the $\Pe\PGm$ channel highlights the great improvements made in the identification of \tauh candidates.

\begin{table}[htbp]
\centering
\caption{Observed postfit yields for each process and for each region used in the fit. The ``$\ttbar\to$ other'' category includes both lepton$+$jets and dilepton decays that do not fit the signal definition. The ``$\PW\PW\to$ other'' category similarly includes fully leptonic decays. Finally, the ``Other'' category includes V$\PGg$ and Higgs boson samples. 
\label{Tab:yields}
}
\cmsTable{
\begin{tabular}{lr@{$\,\pm\,$}lr@{$\,\pm\,$}lr@{$\,\pm\,$}lr@{$\,\pm\,$}lr@{$\,\pm\,$}l}
\multicolumn{1}{c}{{Region}} & \multicolumn{2}{c}{{WW}} & \multicolumn{2}{c}{{1b}} & \multicolumn{2}{c}{{2b}} & \multicolumn{2}{c}{{SS}} & \multicolumn{2}{c}{{DY}}\\
\hline
$\PW\PW\to\Pell \tauh$ & 5533&49    & 782&12     & 89.1&1.5     & 31.30&0.60    & 1298&14 \\
$\ttbar\to \Pell \tauh\PGn\PAGn \PQb\PAQb$ & 4483&18    & 16\,407&62   & 20\,018&57 & 33.95&0.47    & 7625&26 \\[\cmsTabSkip]

Nonprompt bkg & 65\,140&220  & 8432&90    & 731&43   & 18\,632&98 & \multicolumn{2}{c}{\ \ \ \ \ N/A} \\
Drell-Yan & 17\,310&110  & 1942&27    & 283&21   & 2303&44  & 35\,026\,100&5300 \\
$\ttbar\to $ other & 763.9&3.1      & 2723&10    & 3712&15  & 146.4&1.2    & 54\,341&62 \\
$\text{Single}$ \PQt & 1500.9&4.9     & 3314&16    & 1331.3&7.7   & 11.44&0.19     & 6874&19 \\
Other & 833.0&3.2      & 313.6&3.5      & 78.9&1.8     & 410.3&3.3     & 79\,350&380 \\[\cmsTabSkip]

Total expected & 95\,570&620   & 33\,910&330  & 26\,240&220 & 21\,570&260 & 35\,176\,000&11\,000 \\
Data    & \multicolumn{2}{c}{95\,654}   & \multicolumn{2}{c}{33\,890}  & \multicolumn{2}{c}{26\,260} & \multicolumn{2}{c}{21\,460} & \multicolumn{2}{c}{35\,175\,626} \\
\end{tabular}
}
\end{table}

\begin{table}[htbp]
\centering
\caption{Summary of expected and observed signal strengths ($\mu$) and cross sections ($\sigma$) for the processes studied. The uncertainties include both statistical and systematic effects. The uncertainty in the expected signal strength is evaluated through a fit on the Asimov data set~\cite{Cowan:2010js}.}
\renewcommand{\arraystretch}{1.3}
\begin{tabular}{ccccc}
             & \multicolumn{2}{c}{Expected} & \multicolumn{2}{c}{Observed} \\
Process      & $\mu$ & $\sigma$~[pb] & $\mu$ & $\sigma$~[pb] \\ \hline
$\PW\PW$     & $1.000^{+0.092}_{-0.090}$ & $128^{+12}_{-11}$
             & $1.133^{+0.095}_{-0.092}$ & $144^{+12}_{-12}$ \\
$\ttbar$     & $1.000^{+0.036}_{-0.034}$ & $924^{+33}_{-31}$
             & $0.983^{+0.036}_{-0.036}$ & $908^{+33}_{-33}$ \\
\end{tabular}
\label{Tab:xsections}
\end{table}

\begin{figure}[hbtp!]
\centering
\includegraphics[width=0.49\textwidth]{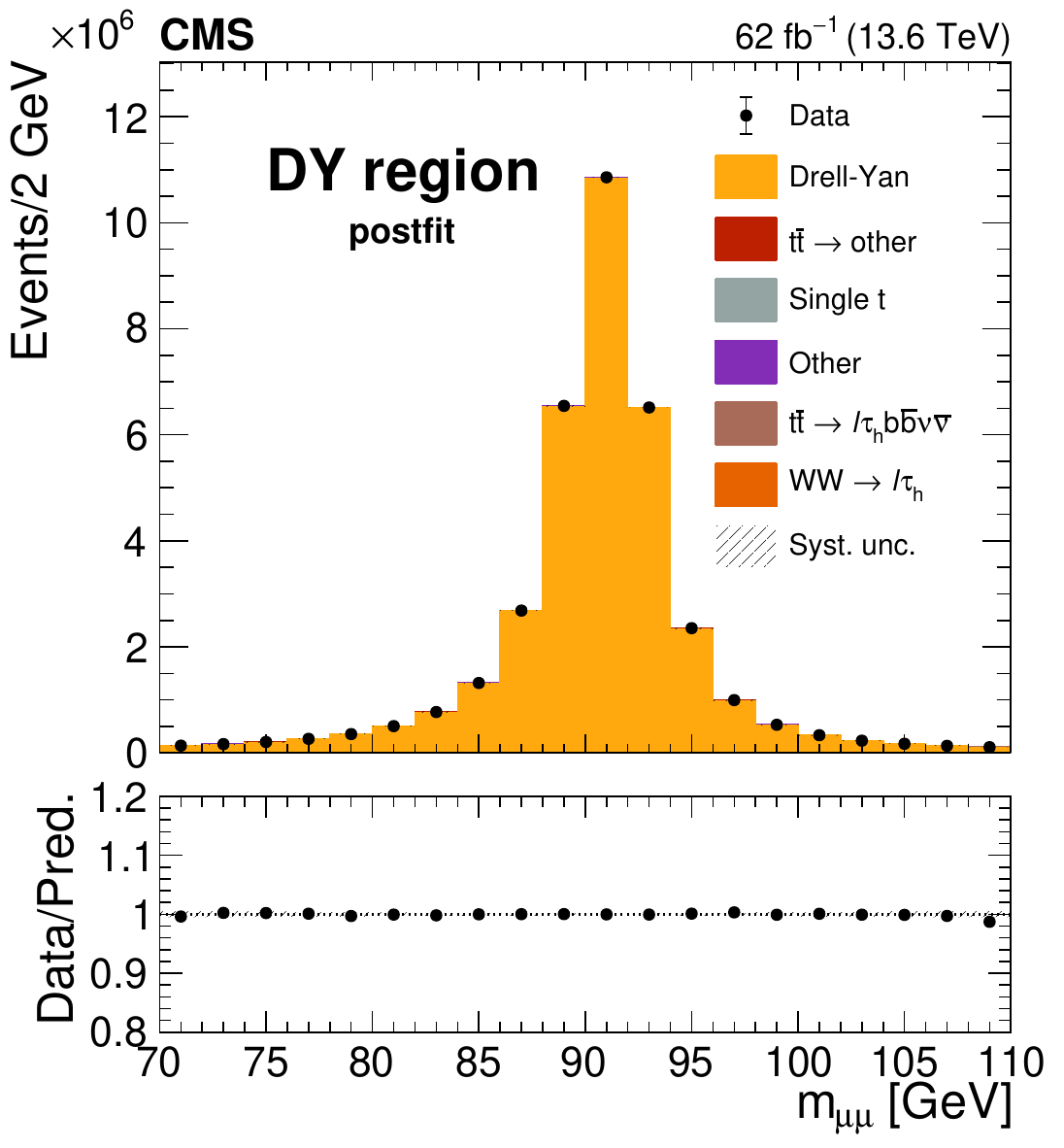}
\includegraphics[width=0.49\textwidth]{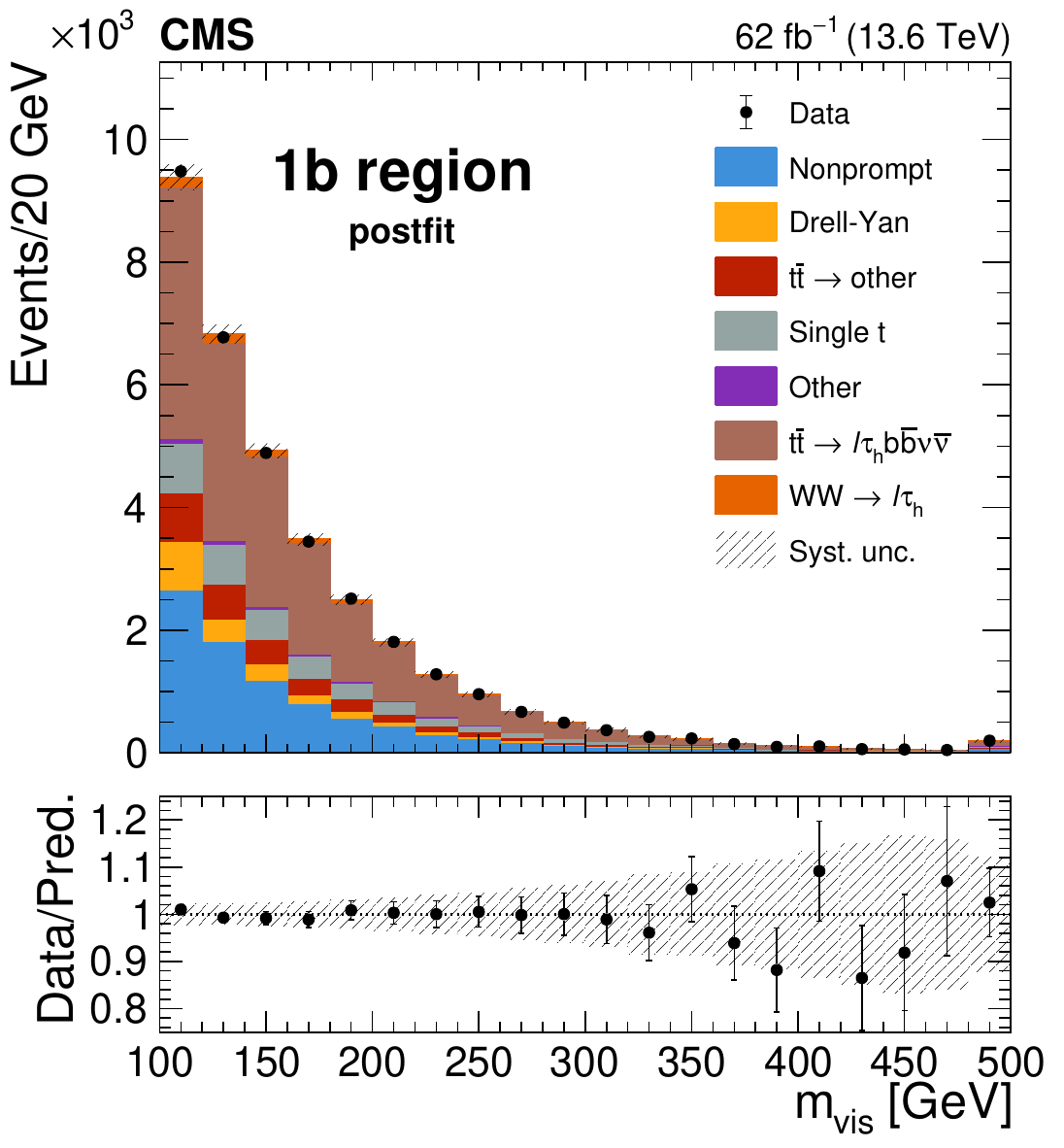}
\includegraphics[width=0.49\textwidth]{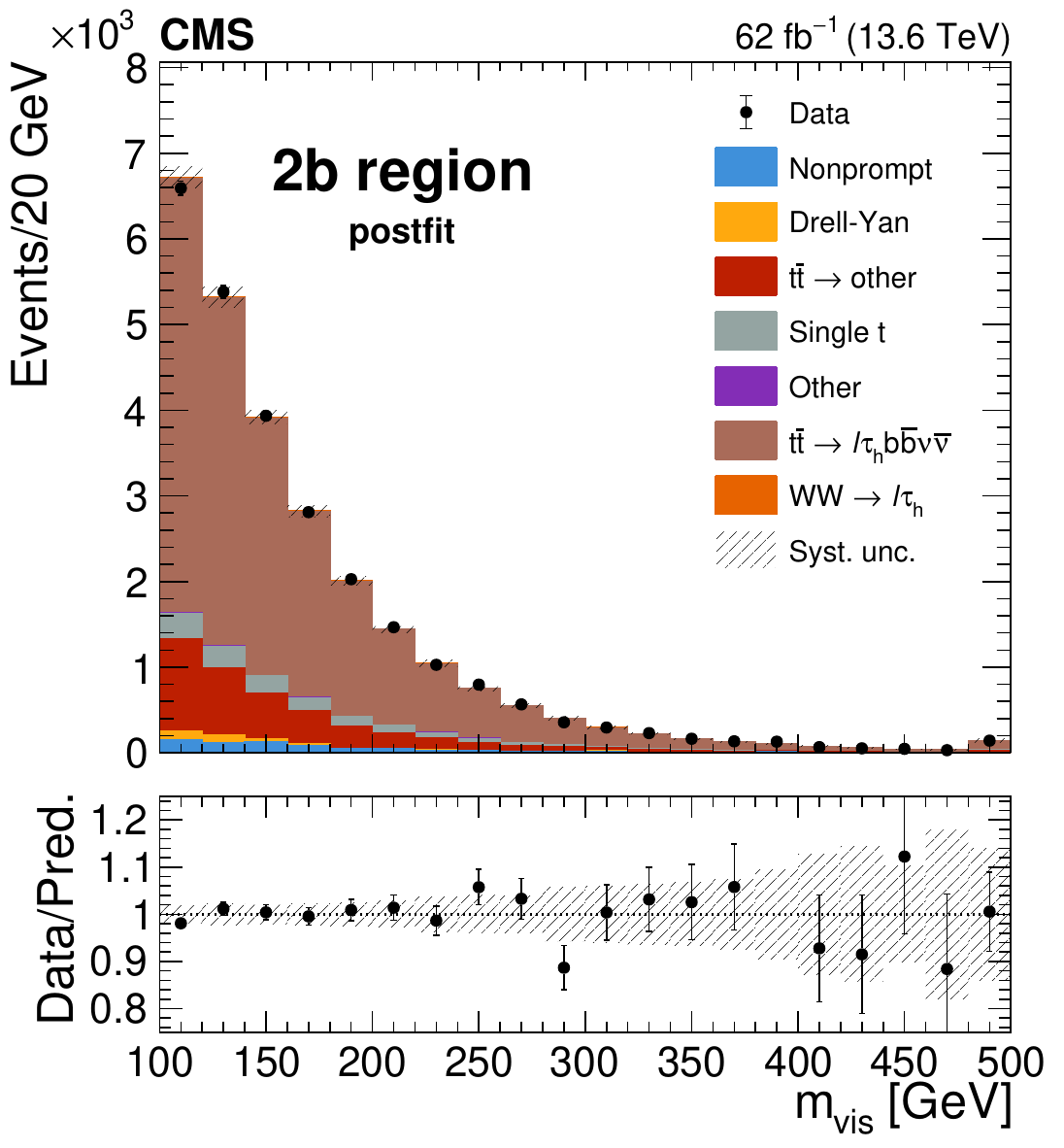}
\includegraphics[width=0.49\textwidth]{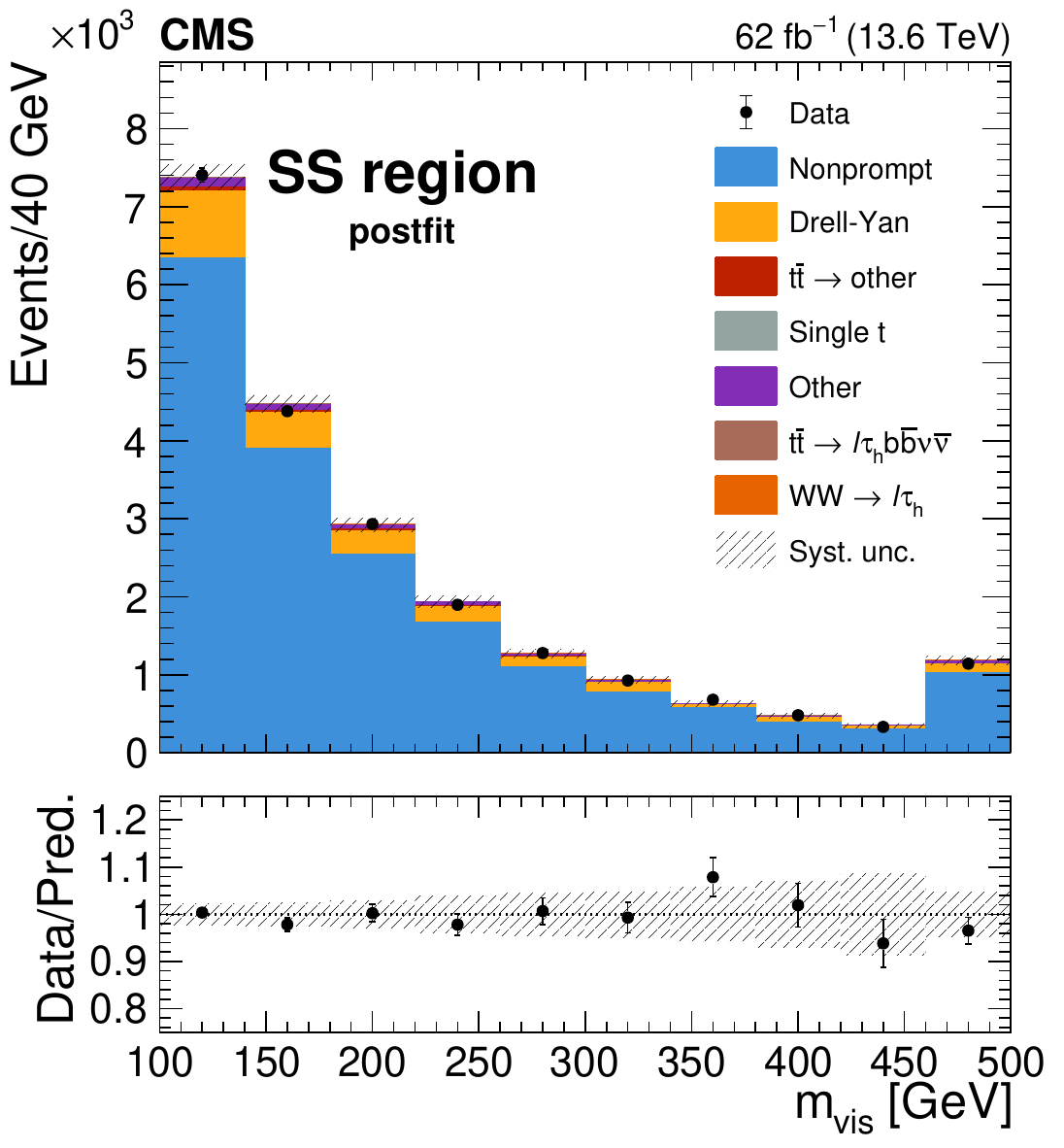}
\caption{Post-fit invariant mass distributions, for data and expectations, in four of the fit regions: DY (upper left), 1$\PQb$ (upper right), 2$\PQb$ (lower left), and SS (lower right). The ``Other'' category includes $\PV\PV$, $\PV\PV\PV$, $\PV\PGg$, $\PV\PV\PGg$, and Higgs boson backgrounds. The shaded areas represent the full systematic uncertainty, whereas the vertical bars represent the statistical uncertainty on the data. The last bins (except for the DY region) include the overflow events. The lower panels show the ratio between data and prediction.~\label{Fig:postfit}}
\end{figure}

\begin{figure}[hbtp!]
\centering
\includegraphics[width=0.49\textwidth]{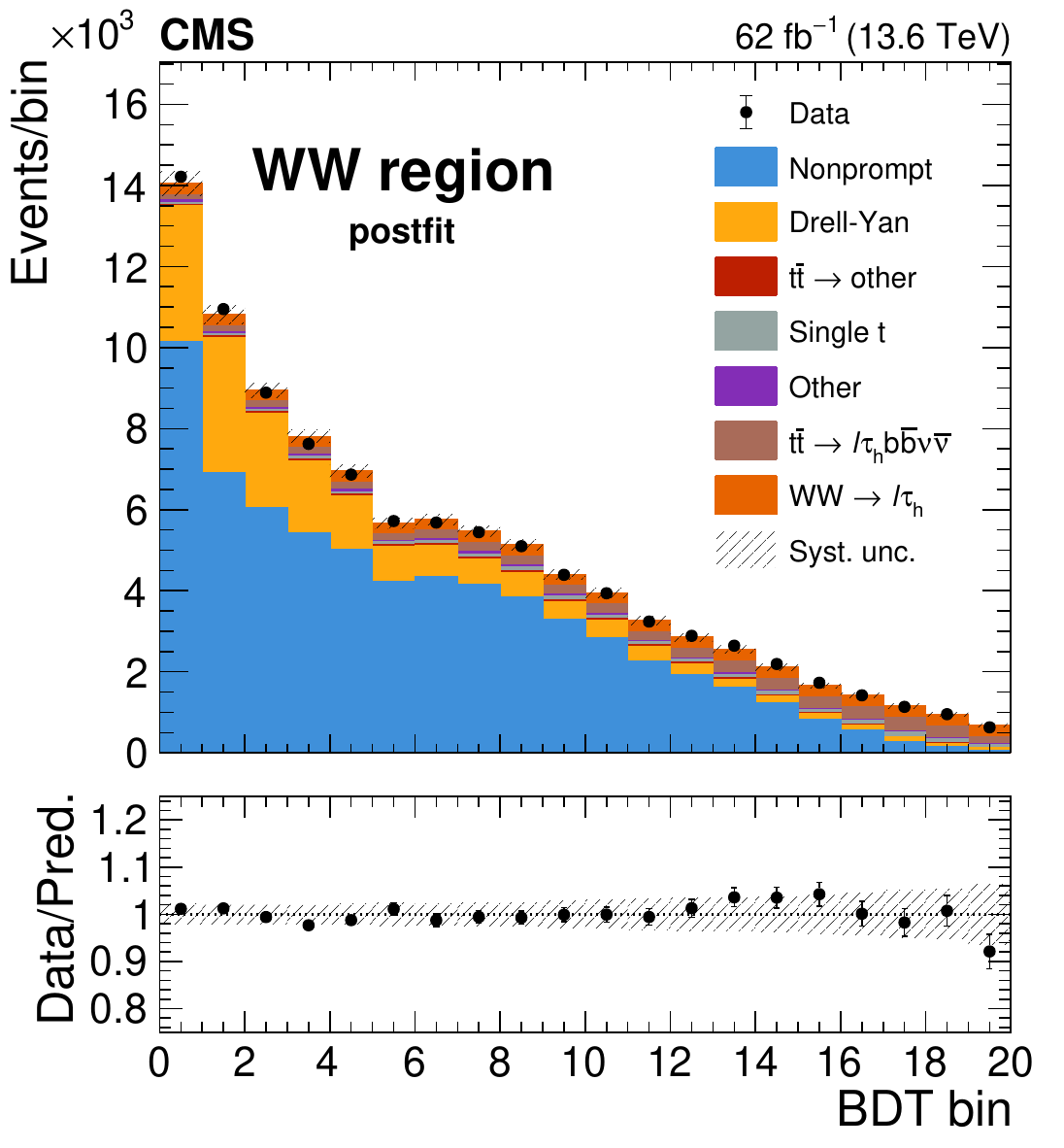}
\caption{Post-fit BDT discriminator output distribution for the $\PW\PW$ region, for data and expectations. The ``Other'' category includes $\PV\PV$, $\PV\PV\PV$, $\PV\PGg$, $\PV\PV\PGg$, and Higgs boson backgrounds. The shaded areas represent the full systematic uncertainty, whereas the vertical bars represent the statistical uncertainty on the data. The lower panels show the ratio between data and prediction.}
\label{Fig:postfit-2}
\end{figure}

Figures~\ref{Fig:postfit} and~\ref{Fig:postfit-2} show distributions after the fit to data for all regions used in the measurement. 
Good agreement is found between the observed number of events in data and those expected in all the regions.

\begin{figure}[hbtp!]
\centering
\includegraphics[width=0.65\textwidth]{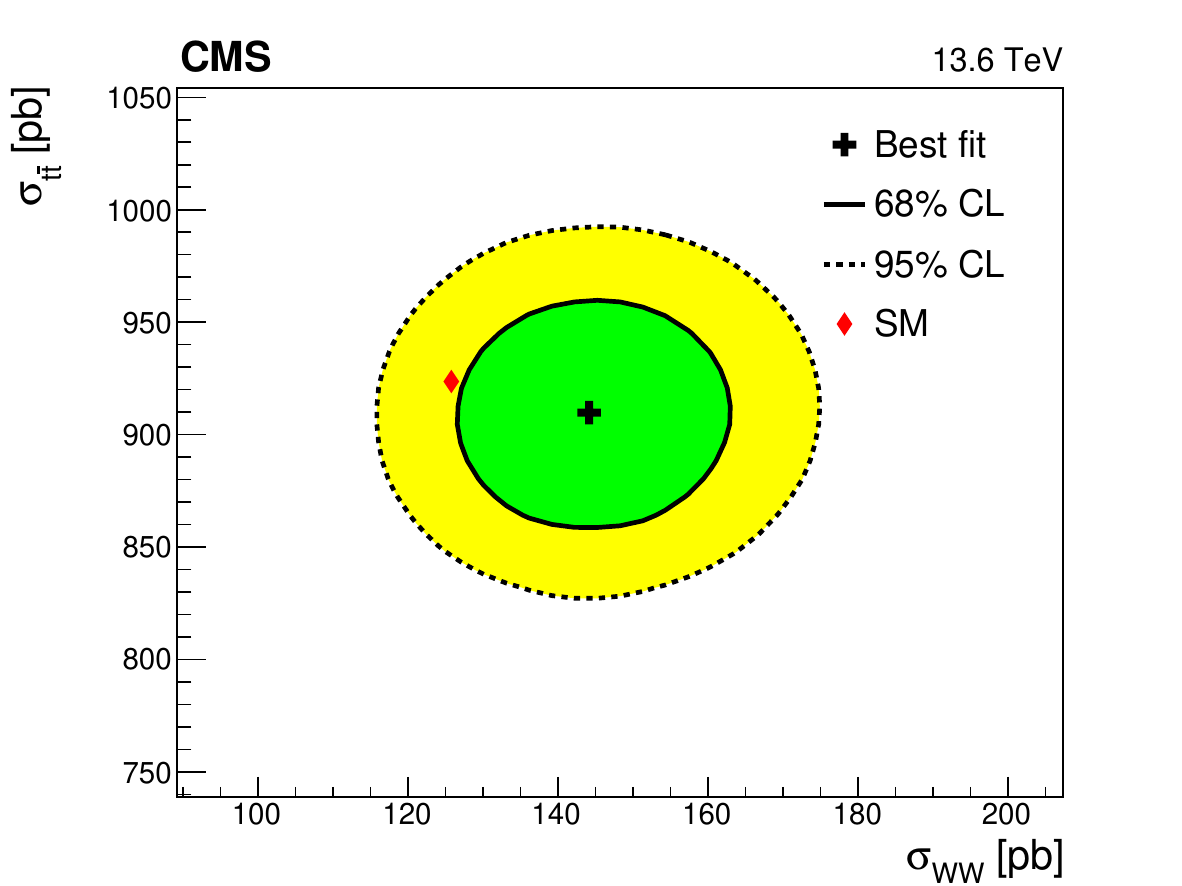}
\caption{The observed 2-dimensional 68\% CL and 95\% CL intervals of the scan of $\sigma_{\PW\PW}$ vs. $\sigma_{\ttbar}$.\label{Fig:xsec_2D}}
\end{figure}

The observed 68\% and 95\% confidence level (CL) intervals of the 2D scan for the $\PW\PW$ cross section and the \ttbar cross section are shown in Fig.~\ref{Fig:xsec_2D}. The correlation between the two measurements is shown to be weak, with a correlation factor of 0.01. This highlights the fact that the fit strategy greatly reduces the impact of the \ttbar background on the \WW measurement.

\begin{figure}[hbtp!]
\centering
\includegraphics[width=0.65\textwidth]{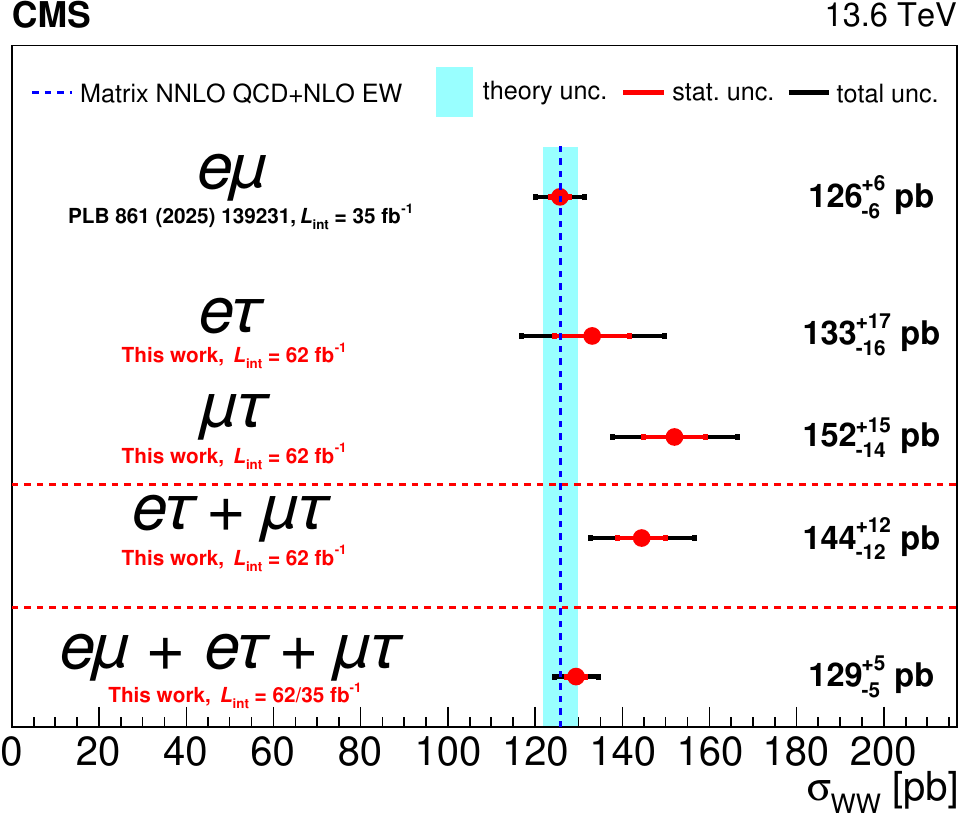}
\caption{Measured $\PW\PW$ production cross section ($\sigma_{\PW\PW}$) for each individual final state, combining $\PGm\tauh$ and $\Pe\tauh$ final states, and for the combination of $\Pe\PGm$~\cite{Hayrapetyan_2025}, $\Pe\tauh$ and $\PGm\tauh$ channels. The obtained values are compared to the theoretical cross section value of 125.8 pb, obtained via \textsc{Matrix}~v2.1.0~\cite{Grazzini:2019jkl} at NNLO in QCD and NLO in EW corrections.~\label{Fig:SignalStrengths}}
\end{figure}

The results of this study are combined with the previous measurement of \WW production in the final state with one electron and one muon at 13.6\TeV~\cite{Hayrapetyan_2025}. 
Inclusive signal strengths in the individual final states are compared, and a global signal strength for \WW production is derived. 
Results are shown in Fig.~\ref{Fig:SignalStrengths}. The combined precision on the inclusive $\PW\PW$ cross section is about $4.0\%$, improving on the previous precision, which was $4.3\%$. The cross section as estimated from final states including $\tau$ leptons is higher than the previous measurement, but compatible with the standard model prediction at the level of around one standard deviation.

\section{Summary}
\label{sec:summary}

A simultaneous measurement of the $\PW\PW$ and \ttbar cross sections in proton-proton collisions at $\sqrt{s}=13.6\TeV$ is performed.
The $\PW\PW$ production cross section is measured in the final state with one $\PW$ boson decaying to a light lepton (electron or muon) and the other to a $\PGt$ lepton identified through its hadronic decay ($\tauh$), in the process $\WW\to\Pell\tauh\PGn\PAGn$, where $\Pell=\Pe,\PGm$. 
The \ttbar cross section is measured in the corresponding dilepton final state from the decay $\ttbar\to \Pell\PGn_{\Pell}\tauh\PGn_{\PGt}\PQb\PAQb$. 
This analysis represents the first measurement of the inclusive $\PW\PW$ production cross section including hadronic $\PGt$ decays, as well as the first measurement of the \ttbar production cross section including \tauh decays in pp collisions at $\sqrt{s}=13.6\TeV$.
The simultaneous measurement allows a significant reduction of the impact of the \ttbar background to the \WW measurement, and achieves a precision approaching that of previous measurements in the $\WW\to\Pe\PGm$ channel. Several signal- and background-enriched regions are exploited in the fit, in order to reduce the impact of uncertainties in the identification of jets coming from $\PQb$ quarks and to better control the backgrounds. A good agreement between data and prediction is achieved in all regions, both for the backgrounds estimated through simulation and the nonprompt backgrounds estimated using data.
The measured cross sections of inclusive $\PW\PW$ and \ttbar production are $\sigma_{\PW\PW}=144\pm12\unit{pb}$ and $\sigma_{\ttbar}= 908\pm33\unit{pb}$. The \WW cross section is further combined with the one measured in the $\Pe\PGm$ final state, improving the previous precision from $4.3\%$ to $4.0\%$. The combined value is $\sigma_{\PW\PW}=129\pm5\unit{pb}$. The \ttbar cross section measurement features a significant improvement of the precision compared to previous measurements in the same final state at $13\TeV$, and a similar precision compared to measurements made at $13.6\TeV$ in $\Pe\PGm$ events. These achievements highlight the experimental progress made on the identification of hadronic tau decays.

\begin{acknowledgments}
We congratulate our colleagues in the CERN accelerator departments for the excellent performance of the LHC and thank the technical and administrative staffs at CERN and at other CMS institutes for their contributions to the success of the CMS effort. In addition, we gratefully acknowledge the computing centres and personnel of the Worldwide LHC Computing Grid and other centres for delivering so effectively the computing infrastructure essential to our analyses. Finally, we acknowledge the enduring support for the construction and operation of the LHC, the CMS detector, and the supporting computing infrastructure provided by the following funding agencies: SC (Armenia), BMFWF and FWF (Austria); FNRS and FWO (Belgium); CNPq, CAPES, FAPERJ, FAPERGS, and FAPESP (Brazil); MES and BNSF (Bulgaria); CERN; CAS, MoST, and NSFC (China); MINCIENCIAS (Colombia); MSES and CSF (Croatia); RIF (Cyprus); SENESCYT (Ecuador); ERC PRG and PSG, TARISTU24-TK10 and MoER TK202 (Estonia); Academy of Finland, MEC, and HIP (Finland); CEA and CNRS/IN2P3 (France); SRNSF (Georgia); BMFTR, DFG, and HGF (Germany); GSRI (Greece); MATE and NKFIH (Hungary); DAE and DST (India); IPM (Iran); SFI (Ireland); INFN (Italy); MSIT and NRF (Republic of Korea); MES (Latvia); LMTLT (Lithuania); MOE and UM (Malaysia); BUAP, CINVESTAV, CONACYT, LNS, SEP, and UASLP-FAI (Mexico); MOS (Montenegro); MBIE (New Zealand); PAEC (Pakistan); MSHE, NSC, and NAWA (Poland); FCT (Portugal); MESTD (Serbia); MICIU/AEI, PCTI, Comunidad de Madrid, and Xunta de Galicia (Spain); MOSTR (Sri Lanka); Swiss Funding Agencies (Switzerland); NSTC (Taiwan); MHESI (Thailand); TUBITAK and TENMAK (T\"{u}rkiye); NASU (Ukraine); STFC (United Kingdom); DOE and NSF (USA).

\begin{sloppypar}
\setlength\emergencystretch{\hsize}
\hyphenation{Rachada-pisek} Individuals have received support from the Marie-Curie programme and the European Research Council and Horizon 2020 Grant, contract Nos.\ 675440, 724704, 752730, 758316, 765710, 824093, 101115353, 101002207, 101001205, and COST Action CA16108 (European Union); the Leventis Foundation; the Alfred P.\ Sloan Foundation; the Alexander von Humboldt Foundation; the Science Committee, project no. 22rl-037 (Armenia); the Fonds pour la Formation \`a la Recherche dans l'Industrie et dans l'Agriculture (FRIA) and Fonds voor Wetenschappelijk Onderzoek contract No. 1228724N (Belgium); the Beijing Municipal Science \& Technology Commission, No. Z191100007219010, the Fundamental Research Funds for the Central Universities, the Ministry of Science and Technology of China under Grant No. 2023YFA1605804, the Natural Science Foundation of China under Grant No. 12535004, and USTC Research Funds of the Double First-Class Initiative No.\ YD2030002017 (China); the Ministry of Education, Youth and Sports (MEYS) of the Czech Republic; the Shota Rustaveli National Science Foundation (Georgia); the Deutsche Forschungsgemeinschaft (DFG), among others, under Germany's Excellence Strategy -- EXC 2121 ``Quantum Universe" -- 390833306, and under project number 400140256 - GRK2497; the Hellenic Foundation for Research and Innovation (HFRI), Project Number 2288 (Greece); the Hungarian Academy of Sciences, the New National Excellence Program - \'UNKP, the NKFIH research grants K 131991, K 138136, K 143460, K 143477, K 147557, K 146913, K 146914, K 147048, TKP2021-NKTA-64, 2026-4.1.1-MISSZI\'{O}K-2026-00005 and 2025-1.1.5-NEMZ\_KI-2025-00004, and MATE KKP and KKPCs Research Excellence and Flagship Research Groups grants (Hungary); the Council of Science and Industrial Research, India; ICSC -- National Research Centre for High Performance Computing, Big Data and Quantum Computing, FAIR -- Future Artificial Intelligence Research, funded by the NextGenerationEU program, and the Italian Ministry of University and Research (MUR) under Bando PRIN 2022 -- CUP I53C24002390006, PRIN PRIMULA 2022RBYK7T, and the ``Dipartimento di Eccellenza" program (2023-2027) at the Department of Physics of the University of Pisa (CUP I57G22000720004) (Italy); the Ministry of Science and Higher Education, project no. 2022/WK/14, and the National Science Centre, contracts Opus 2021/41/B/ST2/01369, 2021/43/B/ST2/01552, 2023/49/B/ST2/03273, and the NAWA contract BPN/PPO/2021/1/00011 (Poland); the Funda\c{c}\~ao para a Ci\^encia e a Tecnologia (Portugal); the National Priorities Research Program by Qatar National Research Fund;  MICIU/AEI/10.13039/501100011033, ERDF/EU, ``European Union NextGenerationEU/PRTR'', grants ``Excelencia Mar\'{\i}a de Maeztu'' CEX2025-001620-M and CEX2023-001318-M, projects PID2022-142604OB-C21, PID2022-139519OB-C21, PID2023-147706NB-I00, PID2023-148896NB-I00, PID2023-146983NB-I00, PID2023-147115NB-I00, PID2023-148418NB-C41, PID2023-148418NB-C42, PID2023-148418NB-C43, PID2023-148418NB-C44, PID2024-158190NB-C22, PID2025-175065OB-C21, PID2025-168758OB-I00, PCI2024-155040-2, PCI2024-155032-2, PCI2024-155030-2, PCI2024-155090-2, PCI2024-155026-2, RYC2021-033305-I, RYC2024-048719-I, RYC2024-048318-I, CNS2023-144781, CNS2024-154769, Comunidad de Madrid (grants 2023-T1/COM-29356 and 2022-T1/IND-23859), Plan de Ciencia, Tecnolog\'{\i}a e Innovaci\'on de Asturias, and Xunta de Galicia (CIGUS Network of Research Centres project ED431B 2026/17), Spain; the Chulalongkorn Academic into Its 2nd Century Project Advancement Project, the National Science, Research and Innovation Fund program IND\_FF\_68\_369\_2300\_097, and the Program Management Unit for Human Resources \& Institutional Development, Research and Innovation, grant B39G680009 (Thailand); the Eric \& Wendy Schmidt Fund for Strategic Innovation through the CERN Next Generation Triggers project under grant agreement number SIF-2023-004; the Kavli Foundation; the Nvidia Corporation; the SuperMicro Corporation; the Welch Foundation, contract C-1845; and the Weston Havens Foundation (USA).
\end{sloppypar}
\end{acknowledgments}\section*{Data availability} Release and preservation of data used by the CMS Collaboration as the basis for publications is guided by the  \href{https://doi.org/10.7483/OPENDATA.CMS.1BNU.8V1W}{CMS data preservation, re-use and open access policy}.

\bibliography{auto_generated}
\cleardoublepage \appendix\section{The CMS Collaboration \label{app:collab}}\begin{sloppypar}\hyphenpenalty=5000\widowpenalty=500\clubpenalty=5000\cmsinstitute{Yerevan Physics Institute, Yerevan, Armenia}
{\tolerance=6000
A.~Gevorgyan\cmsorcid{0000-0003-2751-9489}, A.~Hayrapetyan, V.~Makarenko\cmsorcid{0000-0002-8406-8605}, A.~Tumasyan\cmsAuthorMark{1}\cmsorcid{0009-0000-0684-6742}
\par}
\cmsinstitute{Marietta Blau Institute for Particle Physics, Vienna, Austria}
{\tolerance=6000
W.~Adam\cmsorcid{0000-0001-9099-4341}, L.~Benato\cmsorcid{0000-0001-5135-7489}, T.~Bergauer\cmsorcid{0000-0002-5786-0293}, M.~Dragicevic\cmsorcid{0000-0003-1967-6783}, S.~Gundacker\cmsorcid{0000-0003-2087-3266}, A.K.~Guven\cmsorcid{0009-0004-5670-5138}, M.~Jeitler\cmsAuthorMark{2}\cmsorcid{0000-0002-5141-9560}, N.~Krammer\cmsorcid{0000-0002-0548-0985}, A.~Li\cmsorcid{0000-0002-4547-116X}, D.~Liko\cmsorcid{0000-0002-3380-473X}, M.~Matthewman, A.~Pfeiffer\cmsorcid{0000-0001-5328-448X}, J.~Schieck\cmsAuthorMark{2}\cmsorcid{0000-0002-1058-8093}, R.~Sch\"{o}fbeck\cmsAuthorMark{2}\cmsorcid{0000-0002-2332-8784}, M.~Shooshtari\cmsorcid{0009-0004-8882-4887}, N.~Van~Den~Bossche\cmsorcid{0000-0003-2973-4991}, W.~Waltenberger\cmsorcid{0000-0002-6215-7228}, C.E.~Wulz\cmsAuthorMark{2}\cmsorcid{0000-0001-9226-5812}
% ...
\par}
$^{1}$Also at Yerevan State University, Yerevan, Armenia\\
$^{2}$Also at Technische Universit\"{a}t Wien, Vienna, Austria\\
% ...
\end{sloppypar}
\end{document}